\documentclass[aps,prd,reprint,longbibliography,nofootinbib,superscriptaddress,floatfix]{revtex4-2}
\usepackage[T1]{fontenc}
\usepackage{lmodern}
\usepackage{amsmath,amssymb,bm}
\usepackage{graphicx}
\usepackage{xcolor}
\definecolor{myblue}{RGB}{71,81,200}
\usepackage{hyperref}
\hypersetup{colorlinks=true,linkcolor=myblue,citecolor=myblue,urlcolor=myblue}
\newcommand{\Rew}{\operatorname{Re}}
\newcommand{\Imw}{\operatorname{Im}}
\newcommand{\dd}{\mathrm{d}}

\begin{document}

\title{Gravitational-to-electromagnetic conversion by near-extremal \\Kerr--Newman black holes}

\author{Kyriakos Destounis}

\affiliation{CENTRA, Departamento de F\'isica, Instituto Superior T\'ecnico -- IST, Universidade de Lisboa -- UL, Avenida Rovisco Pais 1, 1049-001 Lisboa, Portugal}

\affiliation{School of Applied Mathematical and Physical Sciences -- SEMFE, Physics Department, National Technical University of Athens -- Polytechnic Campus, Zografou 15772, Athens, Greece}

\begin{abstract}
More than half of an incident gravitational wave's power can return to infinity as electromagnetic radiation in our scattering solutions for a highly charged, near-extremal Kerr--Newman black hole. For a circularly polarized quadrupole, that fraction reaches $55\%$ at the threshold of rotational superradiance, where no net energy crosses the horizon. A nonrotating black hole with the same surface gravity converts $21\%$ of the same wave and absorbs most of its power. Two damped oscillations of the rotating black hole coalesce at an exceptional point, and we find numerical evidence of a double pole in the outgoing electromagnetic amplitude. Strong conversion persists when the modes separate. Among the incident wave patterns we studied, the maximum threshold efficiency rises from $58\%$ at coalescence to $59\%$ on a nearby black hole. These rotating efficiencies follow from the reduced radiative equations. Their physical interpretation requires solutions of the full linearized Einstein--Maxwell equations with the prescribed incident waves.
\end{abstract}

\maketitle

\section{Introduction}
\label{sec:intro}

When a gravitational wave (GW) scatters from a charged, rotating black hole, how much of its power returns to infinity as electromagnetic (EM) radiation? Even the electric field of a point charge can radiate when a GW passes~\cite{Boughn:1975qf}. Around a charged black hole the background field couples the two waves at the same frequency~\cite{Gerlach:1974zz,Chitre:1975ex}, and the horizon can absorb or supply energy~\cite{Teukolsky:1974yv,Brito:2015oca}. For a prescribed wave incident on a highly charged, near-extremal Kerr--Newman (KN) black hole, we calculate the reflected GW power, the converted EM power and the signed energy flux through the horizon. This lets us ask whether conversion is strongest where two of the hole's natural resonances merge.

The distinction between incident and escaping power matters even for the simplest wave we study, a circularly polarized quadrupole. At the threshold of rotational superradiance the net horizon flux vanishes, and our rotating solution returns about $55\%$ of the incident power as EM radiation. At the same surface gravity and incident frequency, a nonrotating Reissner--Nordstr\"om (RN) hole absorbs most of the wave. Nearly $96\%$ of the power that escapes is electromagnetic, yet it accounts for only $21\%$ of the incident power.

Spherical symmetry makes the conversion mechanism transparent. An incident GW excites two combinations of gravitational and electromagnetic fields that propagate independently~\cite{Moncrief:1974gw,Moncrief:1974ng,Moncrief:1975sb,Chandrasekhar:1979iz}. Their reflection amplitudes differ, so an EM wave emerges when they recombine. The reverse process converts EM waves into GWs~\cite{Olson:1974nk,Crispino:2009zza}. For unpolarized waves the two conversion cross sections coincide at extremal charge~\cite{Crispino:2015gua}. Alongside calculations of the conversion cross section~\cite{Matzner:1976kj,Fabbri:1977ux,Breuer:1981kd}, Gunter tabulated the scattering matrix for individual multipoles, including the quadrupole~\cite{Gunter:1980conversion}. For plane waves, partial-wave calculations show that converted radiation can dominate at large scattering angles~\cite{OuldElHadj:2021fqi}, a pattern also captured by a Regge-pole description~\cite{OuldElHadj:2023anu}.

For rotating holes, earlier studies followed the coupled waves along short-wavelength rays~\cite{Sibgatullin:1974jq}, derived the EM radiation equation at weak charge~\cite{Chitre:1975ex}, and obtained the angular dependence of conversion at long wavelengths~\cite{Zheng:2026tcb}. At finite wavelength, approximate separable equations~\cite{Dudley:1977zz} and expansions in spin or charge~\cite{Pani:2013wsa,Mark:2014aja} give complementary descriptions. At finite spin and charge, the damped natural oscillations, or quasinormal modes (QNMs), can be computed directly from coupled equations~\cite{Pombo:2026xsj}. Hintz derived an exact separation of the radiative equations and proved real-frequency mode stability for this reduced system~\cite{Hintz:2026jiw}. The separated equations give the QNM spectrum~\cite{Destounis:2026ljd} and, for physical perturbations, the relative GW and EM powers of an outgoing mode~\cite{Motohashi:2026wac}. Here we fix the incoming wave's frequency, polarization and angular profile, and calculate the power it sends into each outgoing field, integrated over all directions.

An exceptional point (EP) offers a way to test how closely those powers track the spectrum. As KN parameters vary, two QNMs can approach one another~\cite{Dias:2015wqa,Dias:2022oqm} and coalesce in both frequency and mode shape~\cite{Arcos:2026eis,Zhao:2026nce}. Near the EP the frequencies are unusually sensitive to small changes in the background~\cite{Destounis:2026qne}. The driven response also depends on how strongly the incident wave excites each mode and how the outgoing amplitudes interfere~\cite{Oshita:2025ibu,Morikawa:2026fzn}. A weak exterior barrier, for instance, can shift a Schwarzschild resonance~\cite{Cheung:2021bol} while leaving the transmission probability nearly unchanged~\cite{Rosato:2024arw}. Charged-scalar amplification in RN can likewise change little as the resonances move~\cite{Destounis:2026ays}.

We compare the EP background with nearby holes at the same surface gravity, driving each at its own rotational threshold. The rotating efficiencies follow from the reduced radiative equations. Their interpretation as physical scattering requires a solution of the full linearized Einstein--Maxwell equations for the chosen incident wave (Sec.~\ref{sec:compatibility}). We find numerical evidence for a double pole in the outgoing EM amplitude at coalescence. Yet optimizing over the same family of incident waves gives $58\%$ conversion at coalescence and $59\%$ on a neighboring hole whose resonances have already separated.

\section{Driven radiative equations}
\label{sec:scattering}

\subsection{Background spacetime and incoming data}
\label{sec:incoming}

We study wave scattering in the exterior of an asymptotically flat Kerr--Newman black hole of mass $M$, angular momentum $J=Ma$, and electric charge $Q$~\cite{Newman:1965my}. We set $G=c=M=1$ and use signature $(-,+,+,+)$. In Boyer--Lindquist coordinates $(t,r,\theta,\phi)$ the line element is
\begin{equation}
 \begin{aligned}
 \dd s^2={}&-\frac{\Delta}{\Sigma}
       (\dd t-a\sin^2\theta\,\dd\phi)^2
       +\frac{\Sigma}{\Delta}\,\dd r^2+\Sigma\,\dd\theta^2\\
 &+\frac{\sin^2\theta}{\Sigma}
       \big[(r^2+a^2)\,\dd\phi-a\,\dd t\big]^2,
 \end{aligned}
 \label{eq:kn-metric}
\end{equation}
where $\Sigma=r^2+a^2\cos^2\theta$ and $\Delta=r^2-2r+a^2+Q^2$. The backgrounds studied here are subextremal, with $a^2+Q^2<1$. The roots $r_\pm=1\pm\sqrt{1-a^2-Q^2}$ of $\Delta$ locate the outer and inner horizons, respectively. We write $R=r_+$ for the event horizon.

The background Maxwell field $F^{(0)}=\dd A^{(0)}$ couples the gravitational and electromagnetic perturbations. In a gauge where the potential vanishes at infinity,
\begin{equation}
 A^{(0)}=-\frac{Qr}{\Sigma}
             (\dd t-a\sin^2\theta\,\dd\phi).
 \label{eq:kn-potential}
\end{equation}
Setting $a=0$ gives the Reissner--Nordstr\"om background used for the nonrotating comparison in Sec.~\ref{sec:rn}.

We decompose the perturbations into Fourier modes $e^{-i\Omega t+im\phi}$, with $\Omega>0$ for the incident wave. We use the four positive-spin radiative equations in phantom gauge~\cite{Hintz:2026jiw}. Appendix~\ref{app:state} specifies the Newman--Penrose (NP) scalars in the Kinnersley tetrad and gives the bulk equations and reduced variables $Y=(Y_0,Y_1,Y_2,Y_3)^{\mathsf T}$. We expand $Y$ in spin-weighted spherical harmonics through degree $L_{\rm ang}$ and retain the coupling between different degrees at fixed $m$. All angular norms are on the full sphere.

With the incoming radial phase removed, write $g_{\rm in}=\lim_{r\to\infty}r\,\delta\Psi_0$ and $f_{\rm in}=\lim_{r\to\infty}r\,\delta\Phi_0$ in the asymptotic physical frame. The incident power for one circular channel in this frame is
\begin{equation}
 P_{\rm in}=\frac{\|g_{\rm in}\|^2}{64\pi\Omega^2}
             +\frac{\|f_{\rm in}\|^2}{8\pi}.
 \label{eq:incident}
\end{equation}
The incoming Jost coefficients of $Y_0$ and $Y_2$ are $g_{\rm in}$ and $-2\sqrt{2}i\Omega f_{\rm in}$, respectively. Appendix~\ref{app:state} derives these relations and explains the different boost normalizations of the incoming and outgoing amplitudes. For the circular quadrupole we set
\begin{equation}
 g_{\rm in}=8\sqrt{\pi}|\Omega|\,{}_2Y_{22},\qquad f_{\rm in}=0,
 \label{eq:circular}
\end{equation}
with no incoming amplitudes in the conjugate positive-spin sector and no radiation incident from the past horizon. This specifies a unit-power wave whose angular profile and helicity are fixed as $\Omega$ varies. In the spherical limit its powers are the averages of the even- and odd-parity powers.

\subsection{Radial matching and mode uniqueness}
\label{sec:matching}

We match a regular ingoing Frobenius basis at the future horizon to incoming and outgoing Jost bases at a finite radius. We factor out the radial phases in Eq.~\eqref{eq:phases} to handle the rapid oscillations of the incoming wave at compactified infinity. We integrate the horizon solutions in radial segments and apply a thin QR factorization after each segment. At the matching radius, expanding the resulting basis in Jost solutions gives the incoming and outgoing coefficient matrices $D$ and $E$. For an incident coefficient vector $a_{\rm in}$, we solve $Dc=a_{\rm in}$ and obtain the outgoing coefficients $Ec$. The triangular factors recover the original horizon coefficients and hence the transmitted flux. Appendix~\ref{app:numerics} gives the update equations and integration settings.

The real-frequency mode-stability theorem excludes nonzero solutions of either reduced radiative system that are ingoing at the future horizon, outgoing at infinity, and regular on the sphere for subextremal KN with $Q\ne0$ and real $\Omega\ne0$~\cite[theorem following Eq.~(2)]{Hintz:2026jiw}. The difference of two scattering solutions with the same incident data would satisfy these homogeneous conditions, which gives uniqueness for the reduced problem. The theorem allows either sign of $\Omega-m\Omega_H$ and thus covers the superradiant range. At $\Omega=m\Omega_H\ne0$, we obtain the ingoing basis by the continuation in Sec.~\ref{sec:threshold} and verify the matching numerically. Section~\ref{sec:compatibility} explains the separate compatibility assumption for the full Einstein--Maxwell equations.

\section{Flux normalization and the superradiant threshold}
\label{sec:flux}

\subsection{Radiation reaching infinity}
\label{sec:outgoing}

After removing the outgoing phase, define $g=\lim_{r\to\infty}r\,\delta\Psi_4$ and $f=\lim_{r\to\infty}r\,\delta\Phi_2$. In the same Fourier sector, the conjugate fields have coefficients $G=[\overline g]_{\Omega m}$ and $F=[\overline f]_{\Omega m}$. We obtain them by conjugating the $(-\Omega,-m)$ amplitudes with the corresponding harmonic phases. To reconstruct the radiation, we use the mixed invariant $e=QY_1(0)/(3\sqrt2 M)$ and the shear variable $Y_3(0)$, together with their conjugate-sector counterparts. Here $0$ denotes compactified infinity. Appendix~\ref{app:outgoing} gives the asymptotic Einstein--Maxwell relations that determine the four amplitudes in the adopted normalization~\cite{Motohashi:2026wac}.

The circular input has zero incident data in the conjugate sector, so the reduced variables there vanish by uniqueness. The corresponding reconstruction equations still relate the outgoing amplitudes. Both helicities can carry power, and the outgoing fluxes are
\begin{equation}
 \begin{aligned}
 P_{\rm GW}^{\rm out}&=\frac{\|g\|^2+\|G\|^2}{4\pi\Omega^2},\\
 P_{\rm EM}^{\rm out}&=\frac{\|f\|^2+\|F\|^2}{2\pi}.
 \end{aligned}
 \label{eq:outgoing}
\end{equation}
We check the four reconstructed amplitudes against independent asymptotic identities for the curvature and connection.

\subsection{Independent horizon flux}
\label{sec:horizon}

Define $\mathcal A=R^2+a^2$, $\Omega_H=a/\mathcal A$, $\kappa_s=(r_+-r_-)/(2\mathcal A)$, and $k_H=\Omega-m\Omega_H$. We boost the ingoing tetrad by $\Delta/[2(r^2+a^2)]$ so that its first leg approaches the future-horizon generator. The horizon shear and the Maxwell field in the corresponding geodesic frame determine the flux~\cite{Hawking:1972hy,Teukolsky:1974yv,Berens:2024czo,Sorce:2017dst},
\begin{equation}
 P_H=\frac{\Omega}{k_H}\int_H\left[
 \frac{|\Psi_{0H}|^2}{4\pi(\kappa_s^2+k_H^2)}
 +\frac{|\Phi_{0H}|^2}{2\pi}\right]\dd A_H .
 \label{eq:horizon-geometric}
\end{equation}
The factor $\Omega/k_H$ converts the flux associated with the horizon generator to the flux of stationary Killing energy for the neutral perturbation. Appendix~\ref{app:horizon} gives the null rotation that makes the first tetrad leg geodesic and recovers the Maxwell amplitude from the phantom-gauge connection. For $k_H\ne0$, the flux in terms of the regular horizon coefficients is
\begin{equation}
 P_H=\frac{\Omega\,[\|Y_0(R)\|^2+\|Y_2(R)\|^2]}
 {64\pi k_H R^2\mathcal A^3(\kappa_s^2+k_H^2)}.
 \label{eq:horizon-state}
\end{equation}
The $Y_0$ term is gravitational and the $Y_2$ term is electromagnetic. For a nonzero transmitted amplitude and positive $\Omega$, $P_H$ has the sign of $k_H$. The perturbation carries no electric charge, so the background charge enters this threshold through $\Omega_H$. For charged scalar waves the horizon electrostatic potential also enters the superradiant condition. In charged de Sitter black holes this allows a growing monopole~\cite{Destounis:2019hca} and narrow amplification peaks from long-lived modes~\cite{Mascher:2022pku}. Acceleration can change the width of the charged-scalar amplification band~\cite{Destounis:2022rpk}.

We compute the reflected fraction $\mathcal R=P_{\rm GW}^{\rm out}/P_{\rm in}$, the conversion efficiency $\eta=P_{\rm EM}^{\rm out}/P_{\rm in}$, and the signed horizon fraction $\alpha=P_H/P_{\rm in}$ independently. We then check $\mathcal R+\eta+\alpha=1$. The EM fraction of the power reaching infinity is $f_{\rm EM}=\eta/(\mathcal R+\eta)$. Energy balance gives
\begin{equation}
 \eta=f_{\rm EM}(1-\alpha).
 \label{eq:share}
\end{equation}
Thus conversion depends on the total power reaching infinity and on the fraction of it carried by the EM field.

\subsection{Continuation at the threshold}
\label{sec:threshold}

At $k_H=0$ the two horizon indicial exponents, $0$ and $\nu=1+ik_H/\kappa_s$, differ by an integer. The $j=1$ step of the Frobenius recurrence for the ingoing basis contains $(1-\nu)^{-1}$. We rescale the columns by $\delta=1-\nu$ to cancel this factor before taking the limit. The rescaled columns span the ingoing subspace for $k_H\ne0$. At threshold the $j=0$ coefficients of $Y_0,Y_2$ vanish. The finite $j=1$ numerator in $Y_1,Y_3$ determines the continued basis. Appendix~\ref{app:numerics} gives the recurrence and its smallest singular value and verifies the conditioning of the incoming matching matrix on all three rotating backgrounds.

Let $b$ be the coefficient vector obtained by matching in the scaled basis. The horizon coefficients of $Y_0,Y_2$ are $\delta b$. Substituting them in Eq.~\eqref{eq:horizon-state} gives the regular expression
\begin{equation}
 P_H=\frac{\Omega k_H\|b\|^2}
 {64\pi R^2\mathcal A^3\kappa_s^2(\kappa_s^2+k_H^2)} .
 \label{eq:threshold}
\end{equation}
At fixed positive $\kappa_s$, the horizon flux goes continuously to zero at threshold. On the EP background the slope with respect to $Mk_H$ for the unit-power circular input is $0.03263$. At $Mk_H=-10^{-5}$ and $+10^{-5}$ we find $P_H=-3.2593\times10^{-7}$ and $+3.2674\times10^{-7}$, respectively. A separate integration gives a centered slope of $0.0326338$ and confirms the sign and energy balance on both sides. Here we take $k_H\to0$ at fixed subextremal geometry. Separate work treats the extremal near-horizon QNM spectrum and the response to tidal fields~\cite{Dias:2022oqm,Gralla:2026vmc}.

For compatible solutions at threshold, Eq.~\eqref{eq:share} reduces to $\eta=f_{\rm EM}$. The vanishing horizon flux fixes the sum of GW and EM powers at infinity. Their partition is set by the coupled scattering amplitudes.

\subsection{Conversion operator and flux balance}
\label{sec:operator}

At fixed background and frequency, let $u$ be a vector of incident GW amplitudes normalized to unit power. The physical incoming sector has $\Omega>0$, $m=+2$, both helicities, and $2\leq\ell\leq L_{\rm in}$. With $L_{\rm in}=6$ there are ten complex input coefficients. To represent the two helicities at the same positive frequency we solve the positive-spin equations in $(+\Omega,+2)$ and $(-\Omega,-2)$ and conjugate the latter amplitudes into the first sector. Both helicities therefore have the same physical $k_H=\Omega-2\Omega_H$. An independent positive-frequency, counter-rotating $m=-2$ wave has $k_H=\Omega+2\Omega_H$ and belongs to a different scattering problem. We repeat selected calculations with $L_{\rm in}=8$. Let $\mathsf R_{\rm GW}$ and $\mathsf T$ map the incident GW amplitudes to reflected GW and outgoing EM amplitudes, respectively. Both maps include angular mixing and both outgoing helicities. Since $\eta(u)=\|\mathsf T u\|^2$, the maximum over this incident space is
\begin{equation}
 \eta_{\max}=\sigma_1(\mathsf T)^2.
 \label{eq:svd}
\end{equation}
The maximum is invariant under unitary changes of the input and output bases. A right singular vector for $\sigma_1$ gives a maximizing incident wave. Both norms here are fixed by powers at infinity. The norm of a bulk resolvent measures the response to a distributed source in a chosen state-space norm and determines the corresponding pseudospectrum~\cite{Destounis:2023ruj}. Examples include the energy norm for gravitoelectric modes of RN~\cite{Destounis:2021lum}, a scalar monopole of vanishing energy norm on de Sitter black-hole backgrounds~\cite{Destounis:2023nmb}, and the different numerical convergence behavior of null and hyperboloidal formulations for Schwarzschild--anti--de Sitter black holes~\cite{Boyanov:2023qqf}.

Using the fluxes of both transmitted sectors, we form the horizon Gram matrix $\mathsf A_H$ so that the absorbed fraction is $u^\dagger\mathsf A_H u$. Conservation for compatible solutions implies the matrix identity
\begin{equation}
 \mathsf R_{\rm GW}^\dagger\mathsf R_{\rm GW}
 +\mathsf T^\dagger\mathsf T+\mathsf A_H=I.
 \label{eq:matrix-balance}
\end{equation}
Checking this identity tests energy balance for coherent superpositions of the incident waves. Appendix~\ref{app:convergence} reports the residuals. For $k_H>0$, $\mathsf A_H$ is positive semidefinite and $\eta_{\max}\leq1$. At threshold $\mathsf A_H=0$, and the two outgoing fields account for all incident power.

\section{Conversion in the near-extremal region}
\label{sec:results}

\subsection{Circular input on the reference background}
\label{sec:reference}

We take as our reference the EP near the previously identified parameters~\cite{Arcos:2026eis},
\begin{equation}
 \begin{aligned}
 (a_{\rm EP},Q_{\rm EP})&\simeq(0.304116510,0.952362666),\\
 \omega_{\rm EP}&\simeq0.564398227-0.028304554i.
 \end{aligned}
 \label{eq:anchor}
\end{equation}
The quoted values come from the negative-spin eigenvalue problem with $N=200$ Chebyshev--Lobatto points and $L_{\rm ang}=14$. They agree at the displayed precision with the independently reported EP of the gravitational-led $(\ell,m)=(2,2)$ fundamental mode and first overtone~\cite{Zhao:2026nce}. We then solve the scattering problem at real $\Omega$ by radial matching as in Sec.~\ref{sec:matching}.

\begin{figure}[tbp]
 \centering\includegraphics[width=\columnwidth]{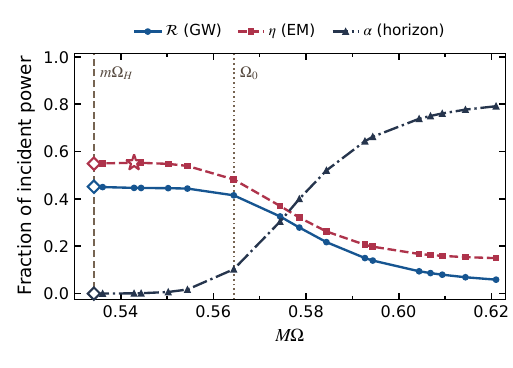}
 \caption{GW reflection $\mathcal R$, EM conversion $\eta$, and signed horizon fraction $\alpha$ for the unit-power circular $(\ell,m)=(2,2)$ wave on the background in Eq.~\eqref{eq:anchor}. We compute the three fluxes independently and sum the fluxes at infinity over both helicities. Vertical lines mark $m\Omega_H$ and $\Omega_0$. The star marks the local conversion maximum at $\Omega_\star$ for $L_{\rm ang}=10$. Open diamonds give the threshold values obtained by canceling the resonant denominator in the ingoing Frobenius recurrence. The horizon Killing-energy flux is zero there.}
 \label{fig:budget}
\end{figure}

For the circular wave in Eq.~\eqref{eq:circular}, Fig.~\ref{fig:budget} shows how the three flux fractions vary with frequency. At $\Omega_0=\Rew\omega_{\rm EP}$ they are $(\mathcal R,\eta,\alpha)=(0.41508,0.48210,0.10282)$. A search in $[0.53609,0.55025]$ gives a local conversion maximum at $\Omega_\star\simeq0.54288$, with $\eta_\star=0.55246$, $\mathcal R_\star=0.44651$, and $\alpha_\star=0.001026$. At the superradiant threshold $m\Omega_H\simeq0.53422$, the same wave gives $\eta=0.54861$ and $\alpha=0$. Under the compatibility condition in Sec.~\ref{sec:compatibility}, more than half the incident power reaches infinity as EM radiation both at threshold and at the local maximum.

\subsection{Frequency comparisons along the detuning path}
\label{sec:detuning}

We keep the circular input fixed and follow the two quasinormal poles $\omega_\pm$ along
\begin{equation}
 \boldsymbol p(t)=\boldsymbol p_{\rm EP}
       +t(\boldsymbol p_{\rm ref}-\boldsymbol p_{\rm EP}),
 \qquad \boldsymbol p=(a,Q)^{\mathsf T},
 \label{eq:path}
\end{equation}
with $a_{\rm ref}=0.3041149160474578$ and $Q_{\rm ref}=0.9523576757342892$. The dimensionless parameter $t$ gives a displacement of $5.23858\times10^{-6}$ per unit $t$ in the $(a,Q)$ plane. We sample $t=0,1,100,1000$. The center of the pair is $\omega_c=(\omega_++\omega_-)/2$ and the mean damping rate is $\gamma_c=-\Imw\omega_c$. We compare at a common frequency, at equal $(\Omega-\Rew\omega_c)/\gamma_c$ including at the pair centers, and at the local conversion maxima.

\begin{figure*}[t]
 \centering\includegraphics[width=\textwidth]{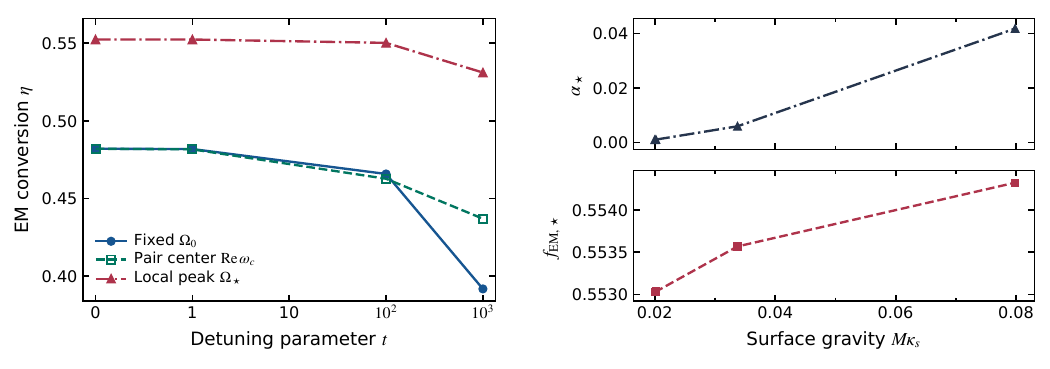}
 \caption{Conversion of the same circular incident wave along the path in Eq.~\eqref{eq:path}. The left panel shows conversion at $\Omega_0$, at each pair center $\Rew\omega_c$, and at each bracketed local peak. The horizontal scale is linear to $t=1$ and logarithmic thereafter. The right panels show the independently computed horizon fraction $\alpha_\star$ and EM share of the escaping power $f_{{\rm EM},\star}$ at those peaks, plotted against surface gravity. The EM share changes by $0.130$ percentage points between the path endpoints, from $55.303\%$ to $55.432\%$. Both comparisons use $L_{\rm ang}=10$ refinements.}
 \label{fig:detuning}
\end{figure*}

At the common frequency $\Omega_0$, the conversion falls from $0.48210$ at $t=0$ to $0.39185$ at $t=1000$, a ratio of $1.2303$. At the respective pair centers the efficiencies are $0.48210$ and $0.43705$. At the local maxima they are $0.55246$ and $0.53116$, a ratio of $1.0401$. These maxima occur at $\Omega=0.54288$ and $0.52773$, respectively. Figure~\ref{fig:detuning} shows how the contrast decreases when the incident frequency is adjusted for each background.

At the local maxima, $\alpha$ rises from $0.001026$ to $0.041786$, while $f_{\rm EM}$ changes from $0.553027$ to $0.554323$. In Eq.~\eqref{eq:share}, the ratios of $1-\alpha$ and $f_{\rm EM}$ between the two backgrounds are $1.04254$ and $0.99766$, respectively. The change in power reaching infinity accounts for almost all of the difference in conversion.

Along the path $\kappa_s$ increases from $0.02000$ to $0.07982$ and $m\Omega_H$ decreases from $0.53422$ to $0.46119$. At the conversion maximum, $k_H$ increases from about $0.0087$ to $0.06654$. The resonances still overlap at $t=1000$, where half the pole separation in units of the mean damping rate is $|\omega_+-\omega_-|/(2\gamma_c)=0.46756$.

\subsection{Fixed surface gravity and incident-state optimization}
\label{sec:controls}

Near extremality, surface gravity sets a damping scale for near-horizon modes. In scalar RN--de Sitter spectra, for example, near-extremal and photon-sphere modes form distinct families~\cite{Cardoso:2017soq} and can respond differently to a weak exterior potential barrier~\cite{Courty:2023rxk}. To control the near-horizon scale in the KN comparison, we vary $a$ and adjust $Q$ to keep $\kappa_s=\kappa_{s,{\rm EP}}$. We choose the incident frequencies using the dimensionless horizon-frame frequency $\chi_H=k_H/\kappa_s$. Table~\ref{tab:controls} gives the EP and the endpoints of the seven-background sequence, at $\delta a=a-a_{\rm EP}=\pm0.005$. Appendix~\ref{app:numerics} describes the sampling and continuation of the poles. Half their separation stays below $0.18\gamma_c$. At the respective pair centers, the circular-wave efficiencies at the tabulated backgrounds are $0.50009$, $0.48210$, and $0.46027$ in order of increasing $a$.

\begin{table}[tbp]
 \caption{Conversion at fixed $\kappa_s$ for the circular quadrupole and for the optimized wave of Sec.~\ref{sec:operator}. The rows at $\chi_\star$ use $\chi_\star=k_H(\Omega_\star)/\kappa_s$, evaluated at the circular-wave maximum on the EP background, for all three backgrounds. Each local maximum is found in its own frequency interval.}
 \label{tab:controls}
 \begin{ruledtabular}
 \begin{tabular}{lccc}
 & \multicolumn{3}{c}{$\delta a$}\\
 Wave and frequency & $-0.005$ & $0$ & $+0.005$\\
 \hline
 Circular, $\chi_H=\chi_\star$ & $0.55243$ & $0.55246$ & $0.54963$\\
 Circular, local peak & $0.55362$ & $0.55246$ & $0.55097$\\
 Circular, $\chi_H=0$ & $0.54487$ & $0.54861$ & $0.55014$\\
 Optimized, $\chi_H=\chi_\star$ & $0.57625$ & $0.56224$ & $0.55830$\\
 Optimized, $\chi_H=0$ & $0.58903$ & $0.58094$ & $0.56971$\\
 \end{tabular}
 \end{ruledtabular}
\end{table}

The circular-wave maxima decrease across the seven samples as $a$ increases. At $\delta a=-0.005$, absorption at the maximum is slightly greater than on the EP background ($\alpha_\star=0.002402$ versus about $0.0010$). The EM fraction of the escaping radiation also increases, from $0.55303$ to $0.55495$, which explains the slightly higher conversion on that background. At threshold the circular-wave efficiency increases with $a$ across the three backgrounds in the table.

\begin{figure}[tbp]
 \centering\includegraphics[width=\columnwidth]{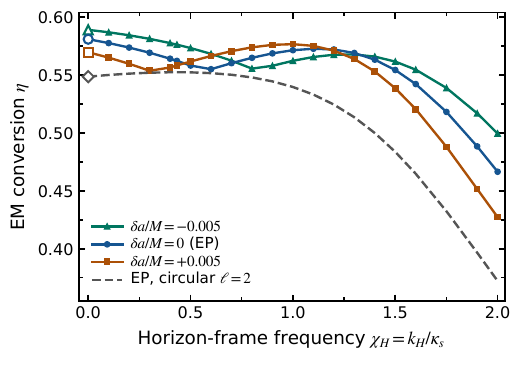}
 \caption{GW-to-EM conversion at fixed surface gravity. The three optimized curves use both incident helicities at positive frequency and $m=2$, with $2\leq\ell\leq6$ and $L_{\rm ang}=10$. Separate calculations with $(L_{\rm ang},L_{\rm in})=(12,8)$ check $\chi_H=0,\chi_\star,1,2$ on each background. The dashed curve gives the circular quadrupole on the EP background. The horizontal coordinate is $\chi_H=k_H/\kappa_s$. Open symbols at $\chi_H=0$ use the continued ingoing horizon basis.}
 \label{fig:block}
\end{figure}

At the circular-wave maximum on the EP background, allowing both quadrupolar helicities raises conversion from $0.55246$ to $0.56026$. Extending the input to $\ell\leq6$ gives $0.56224$. Thus $(0.56026-0.55246)/(0.56224-0.55246)\simeq0.80$ of the gain at this frequency is already attainable by changing the quadrupolar polarization. Figure~\ref{fig:block} shows the optimized efficiencies as a function of $\chi_H$. At threshold the optimum rises from $0.58094$ at the EP to $0.58903$ at $\delta a=-0.005$, a difference of $0.81$ percentage points. Since the horizon flux vanishes for every wave in the incident basis, the change is entirely in how the outgoing power is divided between the two fields. The ordering reverses away from threshold. At $\chi_H=1$ the three optimum efficiencies are $0.56231$, $0.57145$, and $0.57666$ in order of increasing spin. At $\chi_H=2$ they are $0.49954$, $0.46655$, and $0.42738$.

For the three threshold backgrounds in order of increasing $a$, an
independent implementation gives $\eta_{\max}=0.58902618$, $0.58094307$,
and $0.56970964$ (see Appendix~\ref{app:convergence} for the convergence tests). Allowing both quadrupolar helicities alone gives
$0.58763729$, $0.57930790$, and $0.56778464$.  At the EP this accounts
for $94.9\%$ of the gain over the circular quadrupole.  The maximizing
waves carry $99.659\%$, $99.583\%$, and $99.485\%$ of their incident
power in $\ell=2$, respectively.  Each helicity carries one half of the
incident power to the precision quoted.  In the EP optimizer the two
quadrupole amplitudes are in phase.  With the direct quadrupole chosen
real and positive, the direct $\ell=2,3$ coefficients are $0.705632$ and
$-0.030994+0.033498i$.  The conjugate-sector $\ell=3$ coefficient has
the opposite sign in our harmonic convention.

\subsection{Nonrotating comparison at matched surface gravity}
\label{sec:rn}

\begin{figure}[tb]
 \centering\includegraphics[width=\columnwidth]{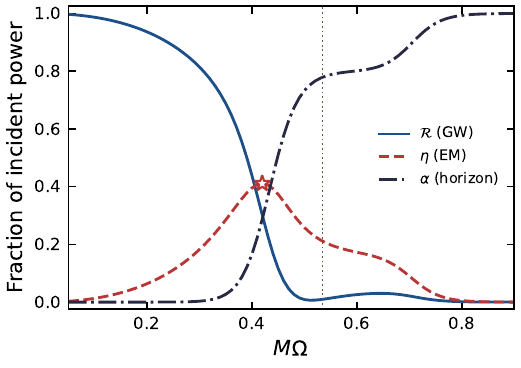}
 \caption{Reflection, conversion and absorption for the circular quadrupole on the RN black hole with $M\kappa_s=0.01999972$ and $Q/M=0.99978278$. The star marks the refined conversion peak. The dotted line marks the threshold frequency of the rotating reference, $M\Omega=0.53421883$, where this RN hole absorbs $77.90\%$ of the incident power.}
 \label{fig:rn-fluxes}
\end{figure}

Matching the RN surface gravity to that of Eq.~\eqref{eq:anchor} gives $Q_{\rm RN}/M=0.99978278$. We integrate the two odd-parity master equations at $\ell=2$, obtain the even-parity reflection amplitudes by the parity transformation~\cite[Eqs.~(5)--(17), (19b)]{OuldElHadj:2021fqi}, and average the two parity powers for the circular input. The horizon amplitudes determine absorption independently. Figure~\ref{fig:rn-fluxes} shows the RN frequency survey. Appendix~\ref{app:rn} gives the numerical settings and a direct integration of both parities.

\begin{table}[tbp]
\caption{The same unit-power circular quadrupole on KN and RN backgrounds with the same surface gravity. The first pair fixes the incident frequency at the KN threshold. The second uses the KN local peak and the highest RN peak in $0.05\leq M\Omega\leq0.90$. All fluxes are fractions of the incident power.}
\label{tab:matched-rn}
\begin{ruledtabular}
\begin{tabular}{llccc}
Frequency choice & Hole & $M\Omega$ & $\eta$ & $\alpha$\\
\hline
Common & KN & 0.53422 & 0.54861 & 0\\
        & RN & 0.53422 & 0.21144 & 0.77896\\
Peak    & KN & 0.54288 & 0.55246 & 0.001026\\
        & RN & 0.41928 & 0.41088 & 0.28620\\
\end{tabular}
\end{ruledtabular}
\end{table}

At the common incident frequency, the nonrotating horizon absorbs $77.90\%$ of the incident power (Table~\ref{tab:matched-rn}). As a result, only $21.14\%$ of the input escapes as EM radiation even though EM radiation accounts for $95.66\%$ of the escaping power. At the respective conversion peaks, EM carries $57.56\%$ of the escaping power on RN and $55.30\%$ on KN. The larger RN absorption again accounts for the lower overall conversion through Eq.~\eqref{eq:share}. Both spin and charge vary when the surface gravities are matched.

At the same incident frequency we also compare at fixed charge, $Q/M=0.9523626661$. The nonrotating hole then has $M\kappa_s=0.179083$ and gives $(\mathcal R,\eta,\alpha)=(0.00963,0.19571,0.79466)$. The lower conversion at this frequency persists under either choice of matching condition.

\section{Contribution of the quasinormal pair}
\label{sec:poles}

\subsection{Multiplicity in the positive-spin scattering problem}

The reference geometry in Eq.~\eqref{eq:anchor} was located by retuning the negative-spin spectral pencil to a double zero. Increasing $L_{\rm ang}$ from 12 to 14 at $N=200$ changes its retuned frequency by $8.81\times10^{-20}$. Along the detuning path the continued roots give $M^2|\omega_+-\omega_-|^2/t=(6.86,6.88,6.94)\times10^{-6}$ at $t=1,3,10$, consistent with the leading square-root splitting. We test multiplicity independently in the positive-spin radial matching problem that supplies the outgoing radiation.

Let $H$ and $O$ be the horizon-ingoing and infinity-outgoing basis matrices at the matching radius. For each basis $X$, select nonsingular rows $X_I$ by pivoted QR at the reference point and use $X_c=X(X_I)^{-1}$ with the same rows throughout the local calculation. This normalization removes the frequency-dependent choice of basis within each subspace. Fixed left and right singular-vector bases $U,V$ of the reference matching matrix give
\begin{equation}
 U^\dagger[H_c,-O_c]V=
 \begin{pmatrix} B&u\\ v&d\end{pmatrix},\qquad
 s(z)=d-vB^{-1}u .
 \label{eq:schur-pole}
\end{equation}
Here $B$ is the complementary square block, $v$ a row, and $d$ a scalar. Where $B$ is invertible, the zeros of $s$ have the multiplicities of the matching determinant, with a one-dimensional kernel at each zero. We retune the four real variables $(a,Q,\Rew z,\Imw z)$ to $s=\partial_z s=0$ and check $\partial_z^2s\ne0$~\cite{Zhao:2026nce}.

\begin{table}[tbp]
 \caption{Positive-spin shooting at increasing angular cutoff. The middle column is the full complex-frequency gap obtained from the first two logarithmic-derivative moments at the \emph{fixed} reference background. The final column is the Euclidean displacement in $(a/M,Q/M)$ needed to retune the double zero at each cutoff. The smallest measured gaps are sensitive to numerical precision.}
 \label{tab:shooting-poles}
 \begin{ruledtabular}
 \begin{tabular}{ccc}
 $L_{\rm ang}$ & $M|\omega_+-\omega_-|$ & $\|\boldsymbol p_L-\boldsymbol p_{\rm EP}\|$\\
 \hline
 4  & $1.72\times10^{-4}$ & $1.85\times10^{-6}$\\
 6  & $3.95\times10^{-6}$ & $5.89\times10^{-10}$\\
 8  & $9.86\times10^{-7}$ & $7.91\times10^{-11}$\\
 10 & $8.72\times10^{-7}$ & $6.35\times10^{-12}$
 \end{tabular}
 \end{ruledtabular}
\end{table}

For this test we match at $3M$ and initialize the outgoing solution with an order-18 series at the end of a complex ray $r/M=3+62e^{0.74i}$; the integration uses relative tolerance $3\times10^{-12}$. At fixed geometry the incoming determinant winds twice on a circle of radius $M|z-\omega_{\rm EP}|=0.0006$, sampled at 48 points. At $L_{\rm ang}=10$ the determinant of the complementary block $B$ has zero winding on this circle, and after QR orthonormalization the selected basis minors have condition numbers below $1.36$ at all nodes. Table~\ref{tab:shooting-poles} shows how the residual splitting decreases. A separate shooting calculation at the same reference had given a full gap of approximately $4\times10^{-5}$. At the retuned $L_{\rm ang}=10$ point the two smallest singular values in units of the largest are $9.2\times10^{-10}$ and $0.238$. A four-point Cauchy differentiation with step $M|\Delta z|=5\times10^{-5}$ gives $|s''|=7.21\times10^4$ in the scaled matching coordinates ($M=1$), $|s'/s''|=1.4\times10^{-9}$, and $\sqrt{2|s/s''|}=2.2\times10^{-7}$. At $L_{\rm ang}=8$, increasing the ray starting distance to $77M$, its angle to $0.79$, and the series order to 20, while tightening the tolerance to $7\times10^{-13}$, shifts the retuned geometry by $4.1\times10^{-11}$ and $M\omega$ by $1.2\times10^{-10}$. These finite-resolution checks support a quadratic zero and quantify the precision with which the two roots can be distinguished.

\subsection{Coupling to the outgoing electromagnetic amplitude}

Let $\mathbf F(\Omega)$ contain both flux-normalized outgoing EM helicities for the circular incident wave. We write the conjugate-amplitude equations in the same Fourier sector before continuing to complex frequency $z$ with the phase origins of Eq.~\eqref{eq:phase-primitives}. The incident normalization on $\Omega>0$ continues as $|\Omega|\mapsto z$. For real $\Omega$ outside a positively oriented contour $\Gamma$ around the pair, its pole contribution is~\cite{Morikawa:2026fzn}
\begin{equation}
 \mathbf F_{\rm pair}(\Omega)=\frac{1}{2\pi i}
 \oint_\Gamma\frac{\mathbf F(z)}{\Omega-z}\,\dd z .
 \label{eq:pair}
\end{equation}
On the three fixed-$\kappa_s$ backgrounds of Table~\ref{tab:controls}, in order of increasing $a$, the incoming matching determinant winds twice on circles of radii $0.008$, $0.006$, and $0.008$ in $Mz$ about their respective pair centers. The determinants for the outgoing reconstruction and scaled asymptotic Jost basis have zero winding there. The nearest additional poles found in the negative-spin spectrum are more than $0.023$ from each center in $Mz$.

Define $\mathbf c_j=(2\pi i)^{-1}\oint_\Gamma(z-\omega_c)^{j-1}\mathbf F(z)\,\dd z$. For two simple poles $\omega_c\pm\delta$ with residues $\mathbf A_\pm$, one has $\mathbf c_2=\delta(\mathbf A_+-\mathbf A_-)$, which can be nonzero even at finite splitting. At a quadratic zero visible in the specified channel, the principal part is
\begin{equation}
 \mathbf F_{\rm pair}(\Omega)=
 \frac{\mathbf c_1}{\Omega-\omega_c}
 +\frac{\mathbf c_2}{(\Omega-\omega_c)^2}.
 \label{eq:laurent}
\end{equation}
To test whether the circular input and EM output couple to the double zero, define the analytic numerator $\mathbf n=s\mathbf F$. In the coordinates of Eq.~\eqref{eq:schur-pole}, write the incident right-hand side as $(b_1,b_2)^{\mathsf T}$. At the zero, $\mathbf n$ is the EM projection of $V(-B^{-1}u,1)^{\mathsf T}(b_2-vB^{-1}b_1)$ after restoring the outgoing Jost normalization. Thus $2\mathbf n/s''$ tests the double-pole coefficient directly. At the retuned $L_{\rm ang}=8,10$ points this vector agrees with the contour moment $\mathbf c_2$ evaluated on the \emph{same} geometry within $2.2\times10^{-6}$ in relative norm. Both evaluations give $\|\mathbf c_2\|=6.33\times10^{-5}$ in the stated phase convention. This agreement supplies numerical evidence for a second-order pole in the specified reduced scattering amplitude. The choice of excitation matters even at fixed geometry. In KN--de Sitter ringdown, varying constraint-satisfying initial data can suppress the term linear in time that multiplies the damped oscillation at an EP~\cite{Destounis:2026xvd}. Here the corresponding coupling is measured for a prescribed incident wave.

At the fixed reference we also integrate on $M|z-\omega_{\rm EP}|=0.004$ with $L_{\rm ang}=10$ and 48 trapezoidal nodes. Halving the node count changes $\mathbf c_2$ by $2.5\times10^{-10}$ in relative norm. At $\Omega_0$ the two terms in Eq.~\eqref{eq:laurent} reproduce the pair integral within $5.9\times10^{-10}$ in relative norm. The remainder $\mathbf F_{\rm rem}=\mathbf F-\mathbf F_{\rm pair}$ interferes with that pair, giving
\begin{equation}
 \begin{split}
 \eta(\Omega_0) &=\|\mathbf F_{\rm pair}\|^2+\|\mathbf F_{\rm rem}\|^2\\
 &\quad+2\Rew\langle\mathbf F_{\rm pair},\mathbf F_{\rm rem}\rangle\\
 &=0.11233+0.29040+0.07937=0.48210 .
 \end{split}
 \label{eq:powersplit}
\end{equation}
An analytic rephasing $\mathbf F(z)\mapsto e^{i\tau z}\mathbf F(z)$ with real $\tau$ changes the individual terms while preserving $\eta$ on the real axis. The complex-frequency signature of the pair coexists with finite, smoothly varying conversion at the real drive frequencies.

\section{Physical scope}
\label{sec:scope}

\subsection{Compatibility with linearized Einstein--Maxwell theory}
\label{sec:compatibility}

A physical metric and vector-potential perturbation in asymptotically flat KN spacetime determines fields satisfying Eq.~\eqref{eq:bulk-radiative} and the boundary identities used for flux extraction. For prescribed incident data, the mode-stability theorem of Sec.~\ref{sec:matching} identifies those fields with the driven reduced solution if the physical solution exists. Establishing existence with the specified incident data and a regular future horizon requires an additional argument. The outgoing radiative extraction likewise assumes a physical Einstein--Maxwell perturbation with the required asymptotic falloff~\cite{Motohashi:2026wac}.

This qualification matters for the optimization. Let $U_{\rm phys}$ denote the subspace of the input space in Sec.~\ref{sec:operator} that admits such a physical solution. For unit-power vectors in this subspace,
\begin{equation}
 \sup_{u\in U_{\rm phys},\,\|u\|=1}\|\mathsf T u\|^2
 \ \leq\ \sigma_1(\mathsf T)^2 .
 \label{eq:physical-subspace}
\end{equation}
Compatibility of every basis input extends by linearity to their superpositions. It is also sufficient for equality in Eq.~\eqref{eq:physical-subspace} to exhibit one compatible maximizing vector. In the absence of either construction, the quoted singular value squared bounds the physical conversion within the tested input space.

The matrix balance in Eq.~\eqref{eq:matrix-balance} checks the sum of the powers for arbitrary coherent inputs in the finite basis. Any unitary mixing of the flux-normalized outgoing channels preserves that sum. The RN calculation, omitted asymptotic traces and separated-mode power ratios also test the individual channel assignments (Appendix~\ref{app:checks}). A constrained Einstein--Maxwell solution at finite $aQ$ with these scattering data would test their physical compatibility throughout the exterior. In the related KN--de Sitter reconstruction, quasinormal-mode boundary conditions fix the homogeneous solutions of the transport equations~\cite{Weller:2026bfn}. Prescribed incident radiation at asymptotically flat infinity requires a corresponding argument for those solutions.

\subsection{Relation to observable radiation}
\label{sec:observational}

The efficiencies are fractions of the incident power, computed by integrating the outgoing fluxes at future null infinity. For a compatible maximizing wave at threshold on the EP background, the outgoing EM-to-GW power ratio would be $0.58094/(1-0.58094)\simeq1.39$. The outgoing EM wave has the incident frequency. With units restored, the reference threshold corresponds to $f=\Omega/(2\pi)\simeq173\,{\rm Hz}\,(100M_\odot/M)$ in the source frame. A prediction for an observer would also require the incident amplitudes and phases, the outgoing angular pattern, and EM propagation through any surrounding plasma~\cite{Cannizzaro:2024yee}. For a binary ringdown, the perturbations are excited by the merger and require a source calculation~\cite{Berti:2025hly}.

Calculations with matter around a static black hole illustrate the limits of an electrovacuum prediction. Dilute halos redshift the gravitational ringdown~\cite{Cardoso:2021wlq,Pezzella:2024tkf}. At larger compactness the axial and polar frequencies can acquire different shifts~\cite{Destounis:2026mft}, and an incident gravitational wave packet can excite a fluid mode visible in the late signal~\cite{Cardoso:2022whc}. The effect also depends on the incident field. In a charged black-hole halo model the massless charged-scalar amplification can remain close to its vacuum value~\cite{Mollicone:2024lxy}.

The rotating backgrounds studied here have $|Q|/M\simeq0.95$. Discharge mechanisms include pair production and preferential accretion of opposite charges from a plasma~\cite{Gibbons:1975kk,Gong:2019aqa}. Rotation in an external magnetic field can induce charge, with estimates for the Galactic-center black hole far below the values considered here~\cite{Zajacek:2018ycb}. Our efficiencies characterize scattering in highly charged electrovacuum for a partial wave or a finite superposition of partial waves. Appendix~\ref{app:checks} uses the differential cross section for plane-wave incidence to test the weak-field limit.

\section{Conclusions}
\label{sec:conclusions}

For a prescribed co-rotating gravitational wave, the reduced Kerr--Newman equations predict conversion of more than half the incident power into electromagnetic radiation on the strongly charged backgrounds studied here. At the rotational threshold, the continued ingoing solution has zero horizon Killing-energy flux at fixed positive surface gravity. Under the physical compatibility condition of Sec.~\ref{sec:compatibility}, the EM fraction of the escaping power then equals the conversion efficiency. It is $54.86\%$ for the incident circular quadrupole at the reference EP. Optimization over both helicities at $m=2$ and $2\leq\ell\leq6$ gives $58.09\%$ at the EP and $58.90\%$ on the lower-spin neighbor at the same surface gravity and its own threshold. These finite-space predictions show that strong conversion persists when the pair of modes separates on the sampled backgrounds.

The horizon flux explains much of the frequency dependence of the comparison. Between the endpoints of the detuning path the ratio of circular-wave conversions decreases from $1.23$ at the common incident frequency to $1.10$ at the respective pair centers and $1.04$ at the local maxima. At these maxima the EM share of the escaping power changes by only $0.13$ percentage points. For the matched RN hole, changing the incident frequency from the KN threshold to the RN conversion peak raises conversion from $21.14\%$ to $41.09\%$ as horizon absorption falls from $77.90\%$ to $28.62\%$. Matching surface gravity changes both the spin and the charge across the KN--RN comparison.

Retuning the positive-spin matching problem gives numerical evidence for a double zero with a one-dimensional null space. Projecting its second-order coefficient onto the incident circular wave and outgoing EM channels reproduces the contour moment. This connects the coalescence to the specified scattering amplitude. The total converted power on the real axis includes interference with the remaining amplitude and is invariant under rephasing of the asymptotic waves.

Combining partial waves would give the angular pattern of the converted radiation for an incident plane wave~\cite{OuldElHadj:2021fqi,Dolan:2008kf,Zheng:2026tcb}. A single circular quadrupole offers a direct test of the threshold prediction in the full linearized Einstein--Maxwell theory. At the rotational threshold of the lower-spin black hole in Table~\ref{tab:controls}, the reduced equations predict that $54.49\%$ of the incident quadrupole's power reaches infinity as electromagnetic radiation. If the full equations admit this incoming wave with a regular future horizon, uniqueness fixes its outgoing fluxes to those found here (Sec.~\ref{sec:compatibility}). A purely gravitational wave would then return to infinity predominantly as electromagnetic radiation, even from a black hole whose two resonances have already separated.

\begin{acknowledgments}
K.D. acknowledges financial support provided by FCT--Funda\c{c}\~ao para a Ci\^encia e a Tecnologia, I.P., under the Scientific Employment Stimulus -- Individual Call -- Grant No.~2023.07417.CEECIND/CP2830/CT0008. K.D. would also like to thank the Funda\c{c}\~ao para a Ci\^encia e Tecnologia (FCT), Portugal, for the financial support to the Center for Astrophysics and Gravitation (CENTRA/IST/ULisboa) through grant No.~UID/PRR/00099/2025 and grant No.~UID/00099/2025. This project has received funding from the European Union's Horizon MSCA-2022 research and innovation programme \textquotedblleft Einstein Waves\textquotedblright\ under grant agreement No.~101131233.
\end{acknowledgments}

\section*{Data availability}
The accompanying Supplemental Material contains the numerical tables for the figures, the fixed-surface-gravity geometries, the optimizing incident vectors, and scripts to reproduce the threshold scattering, complex-frequency matching, contour moments and Reissner--Nordstr\"om calculations. It includes the numerical settings and commands for each calculation. The supplement includes archived circular-wave frequency scans and the production records used for the detuning comparison. Additional original solver inputs are available from the author upon reasonable request.

\section*{AI Use Disclosure}
The author used ChatGPT, Claude and Codex (GPT-6) for literature comparisons, numerical calculations and figure preparation. Appendix~\ref{app:validation} describes the numerical checks. The author takes full responsibility for the manuscript.

\appendix

\section{Radiative state and incoming normalization}
\label{app:state}

In the Kinnersley tetrad, $\ell\cdot n=-1$ and $m\cdot\bar m=1$. Our signature convention gives the same numerical NP scalars as the original radiative equations~\cite{Hintz:2026jiw,Yoshida:2026yly}. In frame-index notation $\Psi_0=C_{\ell m\ell m}$, $\Psi_1=C_{\ell n\ell m}$, $\Psi_4=C_{n\bar m n\bar m}$, $\Phi_0=F_{\ell m}$, $\Phi_1=(F_{\ell n}+F_{\bar m m})/2$, and $\Phi_2=F_{\bar m n}$. For $\Gamma_{ijk}=g(e_i,\nabla_{e_k}e_j)$ we use $\kappa_{\rm NP}=-\Gamma_{m\ell\ell}$ and $\sigma_{\rm NP}=-\Gamma_{m\ell m}$. With $\chi=r-ia\cos\theta$ the positive-spin state is
\begin{equation}
 Y=r\begin{pmatrix}
 \Delta^2\delta\Psi_0\\
 \Delta\sqrt{2}\chi\,\delta\Psi_1\\
 2Q\Delta^2 k\\
 2Q\Delta s
 \end{pmatrix},
 \label{eq:state}
\end{equation}
with spin weights $(2,1,1,2)$. We use the connection variables $k,s$ of the radiative system~\cite{Hintz:2026jiw}, with $Y_2=\sqrt{2}Qr\Delta^2\delta\kappa_{\rm NP}/\chi^2$. The angular basis functions have unit norm in $d\cos\theta$ and azimuthal factor $e^{im\phi}/\sqrt{2\pi}$. The squared full-sphere norm is then the sum of squared harmonic coefficients.

Before the change of radial phase in Appendix~\ref{app:numerics}, the equations
are written in Boyer--Lindquist coordinates. Define $\rho=r+ia\cos\theta$, $\chi=r-ia\cos\theta$,
$\psi_2=\delta\Psi_0$ and $\psi_1=\sqrt{2}\chi\,\delta\Psi_1$.
The connection variables in Eq.~\eqref{eq:state} are
$k=\delta\kappa_{\rm NP}/(\sqrt{2}\chi^2)$ and
$s=\rho\,\delta\sigma_{\rm NP}/\chi^2$.
For the Fourier convention of Sec.~\ref{sec:incoming}, set
$K=am-(r^2+a^2)\Omega$ and $q_\theta=m\csc\theta-a\Omega\sin\theta$.
The radial and angular operators are
\begin{equation}
 \begin{aligned}
 D_j^{\pm}&=\partial_r+j\Delta'/\Delta\pm iK/\Delta,\\
 L_j^{\pm}&=\partial_\theta+j\cot\theta\pm q_\theta .
 \end{aligned}
 \label{eq:bulk-operators}
\end{equation}
Write $B=3/\chi$, $A=3ia\sin\theta/\chi$, $C=\rho/\chi^2$
and $F_\pm=3(M-Q^2/\rho)\pm Q^2\chi/\rho^2$.
The four positive-spin equations are~\cite[Eqs.~(1a)--(1d)]{Hintz:2026jiw}
\begin{equation}
 \begin{aligned}
 (L_2^+-A)\psi_2-(D_0^++B)\psi_1&=-2F_+k,\\
 \Delta(D_2^--B)\psi_2+(L_{-1}^-+A)\psi_1&=2F_-s,\\
 (D_0^++B)s-(L_{-1}^-+A)k&=C\psi_2,\\
 \Delta(D_2^--B)k+(L_2^+-A)s&=2C\psi_1.
 \end{aligned}
 \label{eq:bulk-radiative}
\end{equation}
Projection onto the angular basis of each field gives a first-order radial
system. Its incoming amplitudes are specified by Eq.~\eqref{eq:incoming-jost}.

The asymptotic Kinnersley legs approach $\ell=(1,1,0,0)$ and $n=(1/2,-1/2,0,0)$. The free incoming coefficients of the reduced state satisfy $(Y_0,Y_2)=q_{\rm in}r^4[(\mathcal G_{\rm in},\mathcal K_{\rm in})+O(r^{-1})]$ and are related to the physical amplitudes by
\begin{equation}
 \mathcal G_{\rm in}=g_{\rm in},\qquad
 \mathcal K_{\rm in}=-2\sqrt{2}i\Omega f_{\rm in}.
 \label{eq:incoming-jost}
\end{equation}
Differentiating the incoming phase along $\ell$ gives a factor $-2i\Omega$. The phantom-gauge rotation $b\sim-f_{\rm in}r/Q$ and the background $\Phi_1^{(0)}\sim Q/(2r^2)$ give the second relation in Eq.~\eqref{eq:incoming-jost}. Thus Eq.~\eqref{eq:incident} is $(\|\mathcal G_{\rm in}\|^2+\|\mathcal K_{\rm in}\|^2)/(64\pi\Omega^2)$. The unequal boosts give incoming-to-outgoing plane-wave amplitude ratios of $4$ for the Weyl curvature and $2$ for the Maxwell field. This is the usual gravitational normalization in the Kinnersley tetrad~\cite{Berens:2024czo}.

\section{Asymptotic helicity reconstruction}
\label{app:outgoing}

We factor out the outgoing phase and use $0$ for the boundary $R/r=0$. In the adopted normalization~\cite{Motohashi:2026wac}, the asymptotic traces are
\begin{equation}
 \begin{gathered}
 p=Y_0(0)=\lim_{r\to\infty} r^5\delta\Psi_0,\qquad
 e=\frac{QY_1(0)}{3\sqrt{2}M}=v+\frac{Qj}{3M},\\
 v=\lim_{r\to\infty} r^3\delta\Phi_0,\qquad
 j=\lim_{r\to\infty} r^4\delta\Psi_1 .
 \end{gathered}
 \label{eq:traces}
\end{equation}
The reduced traces are $p$ and $e$. The limits defining $v$ and $j$ are taken in the physical asymptotic tetrad. The angular operators are
\begin{equation}
 \begin{aligned}
 \mathcal R_s&=\partial_\theta-m\csc\theta+a\Omega\sin\theta-s\cot\theta,\\
 \mathcal L_s&=\partial_\theta+m\csc\theta-a\Omega\sin\theta+s\cot\theta,
 \end{aligned}
 \label{eq:angular}
\end{equation}
where $s$ is the input spin weight. The asymptotic Einstein--Maxwell equations in a Bondi frame~\cite{Adamo:2009vu}, after rescaling to the Kinnersley boost, give the Coulomb relation $D j_B=\mathcal R_0^0\psi_{2B}^0/\sqrt{2}+2QF$. Here $D=\partial_u$ and the superscript on $\mathcal R_0^0$ denotes $a=0$. The stationary null rotation $b_0=ia\sin\theta/(\sqrt{2}r)+O(r^{-2})$ converts to the Kinnersley tetrad and gives the $a\Omega\sin\theta$ terms in Eq.~\eqref{eq:angular}. Integrating at nonzero frequency gives
\begin{equation}
 \begin{aligned}
 v&=-\frac{\mathcal R_0\mathcal R_{-1}f}{2\Omega^2},\\
 j&=-\frac{i\mathcal R_0\mathcal R_{-1}\mathcal R_{-2}g}
 {2\sqrt{2}\Omega^3}+\frac{2iQF}{\Omega}.
 \end{aligned}
 \label{eq:hierarchy}
\end{equation}
The phantom-gauge rotation $b_1=-v/(Qr)+O(r^{-2})$ changes the leading shear~\cite{Kozameh:2005ur}, giving
\begin{equation}
 Y_3(0)=2Q\left[\frac{G}{\Omega^2}
 +\frac{\mathcal R_1v}{\sqrt{2}Q}\right].
 \label{eq:shear}
\end{equation}
Substituting in Eqs.~\eqref{eq:traces} and \eqref{eq:shear} gives the first two equations. To obtain the other two, we conjugate the time-domain identities before projecting onto Fourier modes.
\begin{subequations}\label{eq:observer}
 \begin{align}
 Y_3(0)&=\frac{2QG}{\Omega^2}
 -\frac{\mathcal R_1\mathcal R_0\mathcal R_{-1}f}{\sqrt{2}\Omega^2},\\
 e&=-\frac{\mathcal R_0\mathcal R_{-1}f}{2\Omega^2}
 -\frac{iQ\mathcal R_0\mathcal R_{-1}\mathcal R_{-2}g}
 {6\sqrt{2}M\Omega^3}\notag\\
 &\quad+\frac{2iQ^2F}{3M\Omega},\\
 \overline{Y_3}(0)&=\frac{2Qg}{\Omega^2}
 -\frac{\mathcal L_{-1}\mathcal L_0\mathcal L_1F}{\sqrt{2}\Omega^2},\\
 \overline e&=-\frac{\mathcal L_0\mathcal L_1F}{2\Omega^2}
 -\frac{iQ\mathcal L_0\mathcal L_1\mathcal L_2G}
 {6\sqrt{2}M\Omega^3}\notag\\
 &\quad+\frac{2iQ^2f}{3M\Omega}.
 \end{align}
\end{subequations}
The barred traces are Fourier coefficients of the conjugate fields in the same $(\Omega,m)$ sector. For circular incidence, the corresponding reduced sector has zero incoming data and vanishes by real-frequency uniqueness. Its two equations still relate $g,f,G,F$. Solving all four equations gives the amplitudes used in Eq.~\eqref{eq:outgoing}. We use the remaining curvature coefficient $p$ as a check,
\begin{equation}
 p=\frac{\mathcal R_1\mathcal R_0\mathcal R_{-1}\mathcal R_{-2}g}
 {4\Omega^4}
 -\frac{3iMG}{\Omega^3}-\frac{\sqrt{2}Q\mathcal R_1F}{\Omega^2}.
 \label{eq:curvature-check}
\end{equation}
The connection relation $2i\Omega Y_2(0)+\mathcal L_2Y_3(0)=0$ provides a second check.

\section{Horizon frame and absorption}
\label{app:horizon}

After the boost in Sec.~\ref{sec:horizon}, a null rotation about $n$ changes the regular connection according to $\delta\kappa'_{\rm NP}=\delta\kappa_{\rm NP}-(D_H-\kappa_s)b$. Here the derivative along the horizon generator acts as $D_H=-ik_H$ on the mode. The bounded rotation that makes the first leg geodesic gives
\begin{equation}
 \Phi_{0H}=\delta\Phi_0^{\rm reg}
 -\frac{2\Phi_1^{(0)}\delta\kappa_{\rm NP}^{\rm reg}}
 {\kappa_s+ik_H}.
 \label{eq:horizon-maxwell}
\end{equation}
The rotation term gives physical Maxwell flux even in the phantom frame, where $\delta\Phi_0^{\rm reg}=0$. The regular curvature and Maxwell amplitudes are
\begin{equation}
 \begin{aligned}
 \Psi_{0H}&=\frac{Y_0(R)}{4R\mathcal A^2},\\
 \Phi_{0H}&=-\frac{Y_2(R)}{4\sqrt{2}R\mathcal A^2(\kappa_s+ik_H)} .
 \end{aligned}
\end{equation}
The area element is $\dd A_H=\mathcal A\sin\theta\,\dd\theta\,\dd\phi$. Inserting these amplitudes into Eq.~\eqref{eq:horizon-geometric} gives Eq.~\eqref{eq:horizon-state}.

\section{Boundary matching and numerical settings}
\label{app:numerics}

In the units of Sec.~\ref{sec:incoming}, the hyperboloidal coordinates are $T=t+r_*-2r-4\log r$ and $\Phi=\phi+\zeta_\phi(r)$, with $\dd r_*/\dd r=(r^2+a^2)/\Delta$ and $\zeta_\phi'=a/\Delta$. The Jost bases in these coordinates include the phases
\begin{equation}
 \begin{aligned}
 q_{\rm in}&=e^{-i\Omega(2r+4\log r)-im\zeta_\phi},\\
 q_{\rm out}&=e^{i\Omega(2r_*-2r-4\log r)-im\zeta_\phi}.
 \end{aligned}
 \label{eq:phases}
\end{equation}
For an explicit reference convention in the exterior, choose $r_* - r-2\log r\to0$ and $\zeta_\phi\to0$ as $r\to\infty$. In the units $M=1$ the corresponding primitives are
\begin{equation}
 \begin{aligned}
 r_*&=r+A_+\log(r-r_+)-A_-\log(r-r_-),\\
 A_\pm&=\frac{r_\pm^2+a^2}{r_+-r_-},\\
 \zeta_\phi&=\frac{a}{r_+-r_-}\log\!\left(\frac{r-r_+}{r-r_-}\right).
 \end{aligned}
 \label{eq:phase-primitives}
\end{equation}
The logarithms are real for $r>r_+$. Other additive constants rephase the real-frequency channels without changing the powers. Section~\ref{sec:poles} specifies which complex-frequency quantities retain this invariance.

We integrate the horizon-regular Frobenius basis using the angularly projected equations and match it to $\mathsf I=[I_{\rm in},I_{\rm out}]$. The initial thin QR factorization is $H_\epsilon=Q_0R_0$, with $K_0=R_0^{-1}$. After each segment we factor $\widetilde Q_{j+1}=Q_{j+1}R_{j+1}$ and update
\begin{equation}
 K_{j+1}=K_jR_{j+1}^{-1},\qquad
 \mathsf I^{-1}Q_j=\begin{pmatrix}D_j\\E_j\end{pmatrix}.
 \label{eq:qr}
\end{equation}
Solving $D_jc=a_{\rm in}$ gives outgoing coefficients $E_jc$ and regular horizon data $H_0 K_jc$, where $H_0$ is the series coefficient at $r=R$. We apply the factors in $K_j$ using triangular solves. In the scaled horizon basis of Sec.~\ref{sec:threshold}, $b=K_jc$. At a given background and frequency, the same integrated basis serves for all choices of $a_{\rm in}$.

\paragraph{Threshold recurrence.} For an independent calculation we remove the ingoing Boyer--Lindquist phase
and order the phase-stripped state as $X=(Y_0,Y_2)$, $Z=(Y_1,Y_3)$.
Set $d=r_+-r_-$ and $u=(r-r_+)/d$.  The projected equations have the form
$u\partial_u H=(A_0+uA_1+\cdots)H$, where
\begin{equation}
 A_0=\begin{pmatrix}0&0\\ B&\nu I\end{pmatrix},\qquad
 H_0=\begin{pmatrix}I\\ -B/\nu\end{pmatrix} .
\end{equation}
Here $B$ is the lower-left residue in this ordering, $H_0$ sets the
unscaled ingoing horizon basis, and $\nu=1+ik_H/\kappa_s$.
The recurrence $(I-A_0)H_1=A_1 H_0$ then gives
\begin{equation}
 \lim_{k_H\to0}(1-\nu)H_1=\begin{pmatrix}0\\ N\end{pmatrix},
 \qquad N=\left.(B\ \ I)A_1 H_0\right|_{k_H=0}.
\end{equation}
With the full-sphere harmonic normalization and $M=1$, the smallest
singular values of $N$ are $114.7041$, $113.9072$, and $113.1071$ at
$\delta a/M=-0.005,0,+0.005$, respectively.  These values agree at the
displayed precision for $L_{\rm ang}=8,10,12$ in both signed Fourier
sectors.  This verifies the rank of the local continued basis.  For the
global test we orthonormalize the four-field columns in the phase-stripped
state at $r_{\rm match}=50M$ and compute the incoming matrix $D$.  At
$L_{\rm ang}=10$ its two-norm condition numbers are $1.0370$, $1.0359$,
and $1.0356$ at the same three thresholds.  On the EP background at
$Mk_H=-10^{-5}$ and $+10^{-5}$ they are $1.0358604$ and $1.0358586$.
The independently transmitted circular flux fractions there are
$-3.2593334\times10^{-7}$ and $+3.2674235\times10^{-7}$, giving the
centered slope $0.0326338$.

We integrate with DOP853 in double precision, using relative and absolute tolerances of $5\times10^{-13}$ and $5\times10^{-14}$. We use series orders $12$ at the horizon and $16$ at infinity and start at $r_++0.01(r_+-r_-)$. Evaluating $\Delta=(r-r_+)(r-r_-)$ avoids cancellation near the horizon. We extract the series coefficients by discrete Cauchy integrals, with $96$ points on $|1/r|=0.4$ at infinity and $64$ points on $|r-r_+|=(r_+-r_-)/4$ at the horizon. QR segment lengths increase by a factor of $1.8$ up to $r=2M$, followed by spacings of $0.5M$ to $20M$ and $2M$ beyond. We test matching radii of $60M$ and $80M$. At $L_{\rm ang}=8,10$ we use $4L_{\rm ang}+48$ Gauss points. At infinity we extract the radiation using $L_{\rm obs}=L_{\rm ang}+6$ and at least $160$ quadrature points.

For reproducibility, the $N=200$, $L_{\rm ang}=14$ reference used in
Eq.~\eqref{eq:path} has $a_{\rm EP}=0.30411650956387904$,
$Q_{\rm EP}=0.95236266606555677$, and
$\omega_{\rm EP}=0.56439822677213941-0.02830455377034377i$.
These digits specify the numerical reference. For this background,
$M\kappa_s=0.0199997216585$ and $2M\Omega_H=0.5342188267745$.
At fixed $\kappa_s$ the lower- and higher-spin endpoints of
Table~\ref{tab:controls} have $(Q/M,2M\Omega_H)=(0.9539463681,0.5268910419)$
and $(0.9507500022,0.5414815130)$, respectively. Matching the threshold
therefore uses a different incident frequency on each rotating background.

The searches for local maxima along the detuning path use a frequency tolerance of $2\times10^{-5}$, with final evaluations at $L_{\rm ang}=10$. In order of increasing $t$, the brackets are $[0.53609,0.55025]$, $[0.53593,0.55018]$, $[0.52319,0.54440]$, and $[0.47450,0.54440]$. At $\Omega_0$, $t=-1,0,1$ give $\eta=0.482295,0.482101,0.481908$. The ordering of the $t=0,1000$ efficiencies reverses at $\Omega_0+0.03$. Using the independently reported rounded EP coordinates~\cite{Zhao:2026nce} changes $\eta$ by at most $5.5\times10^{-9}$ at $\Omega_0$ and $1.8\times10^{-10}$ at $\Omega_\star$.

We follow the two poles along the detuning path using a bordered Newton iteration at $N=120,L_{\rm ang}=8$ and $120$ working digits. We identify the two-mode subspace by distinct roots, residuals below $7.5\times10^{-39}$ in the eigenvalue equations, and squared principal overlaps of at least $0.8526$ between successive subspaces. At $t=1,100,1000$, refinement to $N=160,L_{\rm ang}=10$ changes the roots by at most $1.41\times10^{-12}$.

To construct the fixed-$\kappa_s$ sequence, write $\epsilon=\sqrt{1-a^2-Q^2}$ and solve $\kappa_s[(1+\epsilon)^2+a^2]=\epsilon$ on the subextremal branch through the EP. Then $Q^2=1-a^2-\epsilon^2$ and the incident frequency is $\Omega=m\Omega_H+\chi_H\kappa_s$. At fixed $M$, specifying both $\kappa_s$ and $\Omega_H$ would fix the background locally. We use $\delta a=0,\pm0.001,\pm0.0025,\pm0.005$, with additional pole continuation steps at $\pm0.00025$. At the endpoints, half the pole separations in units of $\gamma_c$ are $0.179$ and $0.170$. The real parts of the pair centers are $0.55831$ and $0.57053$. The squared principal overlaps of the subspaces exceed $0.9995$. Refining the endpoints from $N=120,L_{\rm ang}=8$ to $N=160,L_{\rm ang}=10$ changes the individual frequencies by at most $6.1\times10^{-13}$. At $\delta a=-0.005,0,+0.005$ the frequency brackets for the local maxima are $[0.53556,0.54689]$, $[0.53922,0.55422]$, and $[0.54348,0.55015]$, respectively. Appendix~\ref{app:convergence} gives the convergence and flux-balance results for this sequence.

At the circular-wave maximum on the EP background, using matching radius $60M$, the cutoffs $(L_{\rm ang},L_{\rm in})=(8,4)$ give $\eta_{\max}=0.5622397473$. The two refinements to $(10,6)$ and $(12,8)$ each give $0.5622397480$ to ten decimal places. We form the horizon Gram matrix in Eq.~\eqref{eq:matrix-balance} by adding the matrices for the two Fourier sectors.

\section{Numerical validation}
\label{app:validation}

\subsection{Convergence and flux balance}
\label{app:convergence}

The largest value of $|\mathcal R+\eta+\alpha-1|$ among the 137 solutions on the frequency and detuning grids is $1.99\times10^{-9}$. In 32 angular resolution comparisons, raising $L_{\rm ang}$ from $8$ to $10$ changes $\eta$ by at most $4.35\times10^{-11}$. Moving the matching radius from $60M$ to $80M$ changes it by at most $1.63\times10^{-10}$. For the fixed-$\kappa_s$ sequence we use 144 solutions and 28 angular resolution comparisons. The largest flux-balance error on this sequence is $2.4\times10^{-9}$ and the largest change with angular resolution is $3.1\times10^{-11}$. At the circular-wave maximum on the EP background, increasing the cutoffs from $(L_{\rm in},L_{\rm ang})=(6,10)$ to $(8,12)$ changes $\eta_{\max}$ by $5.5\times10^{-11}$. The largest residual in the matrix identity~\eqref{eq:matrix-balance} is $2.1\times10^{-9}$ across the cutoffs and matching radii tested. At threshold, with $\mathsf A_H=0$, the residual is $1.6\times10^{-9}$.

Raising $(L_{\rm ang},L_{\rm in})$ from $(10,6)$ to $(12,8)$ at
$r_{\rm match}=50M$ changes each of the three optimized threshold efficiencies in Table~\ref{tab:controls} by less than
$1.5\times10^{-10}$.  The combined changes to $r_{\rm match}=65M$,
the integration tolerance and the far-series order at $(10,6)$ shift
the optima by less than $5.0\times10^{-10}$.  The spectral norm of the
matrix flux-balance defect is below $1.8\times10^{-9}$ over the twelve
threshold calculations.  These checks solve the same reduced four-field
system with independently implemented angular projection, boundary
series, and radial matching.  They use the physical flux and reconstruction
identities given in the paper.

The 63 points in Fig.~\ref{fig:block} use $r_{\rm match}=40M$ and have matrix flux-balance defects below $3.1\times10^{-10}$. Repeating four frequencies on each background with $(L_{\rm ang},L_{\rm in})=(12,8)$ changes the largest conversion efficiency by less than $4.3\times10^{-11}$.

\subsection{Independent checks of the radiative amplitudes}
\label{app:checks}

For the RN circular benchmark at $\ell=m=2$, $Q=0.9523626661$ and $\Omega=0.5643982278$, the master equations give a reflected GW power of $0.01652412536$, an outgoing EM power of $0.17296198330$, and a horizon flux of $0.81051389134$. At $a=0$, the four-field calculation reproduces all three benchmark powers within $8\times10^{-11}$. The energy-balance error of the master-equation calculation is below $4\times10^{-14}$. Direct integration with the odd-parity two-component potential agrees with the master-equation calculation within $2.5\times10^{-14}$. The conversion tends to zero as $Q\to0$. We use plane waves, vacuum metric perturbations reconstructed from Hertz potentials, and exact tetrad transformations to check the incident normalization, curvature-shear relations, and null rotations.

For rotating backgrounds, we construct the positive-spin traces from the separated radial expansions and angular eigenfunctions~\cite[Eqs.~(B.2)--(B.11)]{Motohashi:2026wac}. We use the mixed invariant and shear in Eq.~\eqref{eq:observer} and compare the resulting radiation with the published power ratio~\cite[Eq.~(7.16)]{Motohashi:2026wac}. The first subleading radial coefficient independently gives $Y_0,Y_2$, which are omitted from the reconstruction. Across six choices of background and frequency and both Kerr-connected branches at $L_{\rm ang}=16$, the maximum relative errors are $1.2\times10^{-12}$ for the power ratio and $7.7\times10^{-12},\,2.0\times10^{-13}$ for the two other traces.

A separately written implementation of Eq.~\eqref{eq:bulk-radiative} checks
the rotating circular-wave results away from threshold. It builds the
angular matrices from its own transcription of the equations and from
explicit spin-weighted harmonics. The two codes share the boundary-matching
strategy, incident normalization and flux-extraction formulas. At
$t=0$, $\Omega=\Omega_0$ and $L_{\rm ang}=10$, the second code gives
$(\mathcal R,\eta,\alpha)=(0.41507691,0.48210129,0.10282180)$.
Varying $L_{\rm ang}$ from 8 to 12 and the matching radius from $60M$ to $80M$ changes each flux fraction by less than $3\times10^{-10}$. At $\Omega_0+0.03$, it reproduces
$\eta=0.19812905$ at $t=0$ and $0.20557821$ at $t=1000$, including the
reversal of their ordering relative to $\Omega_0$. Independently locating
the circular-wave maxima in the four brackets of Appendix~\ref{app:numerics}
gives $\eta_\star=(0.55245988,0.55244259,0.55027979,0.53115996)$ for
$t=(0,1,100,1000)$, respectively, in agreement to the displayed precision.
The largest difference between the tabulated horizon fractions at the
separately located peaks is $9.52\times10^{-6}$. The peak frequencies
satisfy the quoted search tolerance.
We repeated the circular-wave integrations at $t=0$ and $t=1000$ using both the common frequency $\Omega_0$ and the archived frequency of the local conversion peak on each background. With $L_{\rm ang}=10$ and $L_{\rm obs}=16$, all three fluxes at $r_{\rm match}/M=60,80$ reproduce the archived numerical records to their stored binary64 precision. A separately implemented positive-spin solver, evaluated with the same binary64 backgrounds and frequencies at $r_{\rm match}=60M$, gives absolute differences below $4.2\times10^{-10}$ in the three flux fractions and $2.4\times10^{-10}$ in $\eta$. The physical interpretation of this agreement is subject to Sec.~\ref{sec:compatibility}.

The second code also approaches the circular-wave threshold from both sides with its ordinary nonresonant horizon series. At $M|k_H|=2\times10^{-6}$ the mean of the two conversion efficiencies is $0.5486106381$ and the centered slope of the signed horizon fraction is $0.03263375$. The flux-balance defect over the six integrations at three offsets stays below $4.1\times10^{-10}$.

We also test the part of the differential conversion cross section that is odd in $a$ for a circular plane wave incident along the rotation axis. Angular stationary phase gives flux-normalized incoming coefficients $u_\ell=(-1)^{\ell-2}\sqrt{\pi(2\ell+1)}/\Omega$, up to a common phase, for unit incident power density. The coherent RN amplitudes agree with an independent parity calculation~\cite{OuldElHadj:2021fqi}. At $Q/M=0.5$ and $a/M=\pm1.2M\Omega$, we use a centered difference to estimate the coefficient linear in spin. The asymptotic KN electromagnetic field gives the weak-field prediction
\begin{equation}
 \partial_{a\Omega}\!\left(\frac{\dd\sigma_\pm}{\dd\Omega_{\rm solid}}\right)
 =\mp\frac{Q^2}{2}(1+x)(1\pm x)^2,\qquad x=\cos\theta ,
\end{equation}
with the upper sign for helicity preservation. The signs and angular dependence agree with the term linear in spin in the long-wavelength calculation~\cite[Fig.~2]{Zheng:2026tcb}. At $\theta=\pi/2$, lowering $M\Omega$ from $0.05$ to $0.00625$ changes the ratio to the weak-field prediction from $1.304$ to $1.031$ for the helicity-preserving channel. The ratio for the helicity-reversing channel stays within $0.003$ of unity. The published erratum corrects higher-order spin terms in the full differential cross section~\cite{Zheng:2026tcb}.

\section{Calculation for the matched RN background}
\label{app:rn}

Let $\Lambda=(\ell-1)(\ell+2)$, $q_{1,2}=3M\mp\sqrt{9M^2+4\Lambda Q^2}$, and $f_{\rm RN}=(r-r_+)(r-r_-)/r^2$. The master potentials for odd parity are~\cite{OuldElHadj:2021fqi}
\begin{equation}
 V_j^{\rm o}=\frac{f_{\rm RN}}{r^2}
 \left[\ell(\ell+1)-\frac{q_j}{r}+\frac{4Q^2}{r^2}\right],
 \qquad j=1,2.
\end{equation}
Using unit-amplitude ingoing master waves at the horizon, extract the incoming and outgoing amplitudes $A_j^{(-)}$ and $A_j^{(+,\mathrm{o})}$ at infinity. Define $r_j^{\rm o}=A_j^{(+,\mathrm{o})}/A_j^{(-)}$ and $\tau_j=|A_j^{(-)}|^{-2}$. The even-parity reflection amplitude uses the factor $r_j^{\rm e}/r_j^{\rm o}=[\Lambda(\Lambda+2)+2i\Omega q_j]/[\Lambda(\Lambda+2)-2i\Omega q_j]$. With $w_1=-q_1/(q_2-q_1)$ and $w_2=q_2/(q_2-q_1)$, a pure incident GW of parity $p$ has
\begin{equation}
 \begin{aligned}
 \mathcal R_p&=|w_1r_1^p+w_2r_2^p|^2,\\
 \eta_p&=w_1w_2\,|r_1^p-r_2^p|^2,\\
 \alpha_p&=w_1\tau_1+w_2\tau_2 .
 \end{aligned}
 \label{eq:rn-flux}
\end{equation}
We average the two parities with equal weights for the circular state. We compute the transmitted power from the ingoing horizon amplitudes and the mixing weights in Eq.~\eqref{eq:rn-flux}.

The original calculation used DOP853 with a twelfth-order horizon expansion, an 86-point frequency survey and a bounded search in $0.41\leq M\Omega\leq0.43$. Refining the near-horizon offset from $0.008(r_+-r_-)$ to $0.002(r_+-r_-)$, raising the asymptotic series order from 18 to 22, and increasing the matching radius from $\max(70,40/(M\Omega))M$ to $\max(105,60/(M\Omega))M$ changed the peak efficiency by less than $10^{-12}$. The relative and absolute ODE tolerances were $(2\times10^{-11},2\times10^{-12})$ and $(2\times10^{-13},2\times10^{-14})$, respectively. The original implementation reported a peak-location change below $10^{-8}$ in $M\Omega$, a maximum survey flux-balance defect below $8\times10^{-11}$, and agreement within $5\times10^{-11}$ for the three powers at the Appendix~\ref{app:checks} benchmark.

A separate implementation supplied with the numerical data starts the ingoing wave $X=e^{-i\Omega r_*}h$ with $h(r_+)=1$. Regularity of the radial equation gives
\begin{equation}
 h'(r_+)=\frac{(V/f_{\rm RN})(r_+)}{f_{\rm RN}'(r_+)-2i\Omega},
 \qquad \frac{\dd r_*}{\dd r}=f_{\rm RN}^{-1}.
\end{equation}
It starts with this first-order expansion, evolves $(X,\dd X/\dd r_*)$ in $\log[(r-r_+)/M]$, and matches to ingoing and outgoing inverse-radius series. The coarse and fine horizon offsets, in units of $r_+-r_-$, are $10^{-5}$ and $2\times10^{-6}$. The corresponding outer series orders are 10 and 14, the matching radii in units of $M$ are $\max(105,30/(M\Omega))$ and $\max(150,45/(M\Omega))$, and the relative ODE tolerances are $4\times10^{-11}$ and $2\times10^{-12}$. The absolute tolerances are $0.03$ times the relative tolerances. The two 86-frequency surveys differ by less than $9.5\times10^{-13}$ in $\eta$ at the same frequencies. The largest absolute flux-balance defects are $2.6\times10^{-10}$ and $1.2\times10^{-11}$, respectively.

For $Q_{\rm RN}/M=0.999782780237$, the refined peak occurs at $M\Omega=0.41927995$ with $(\mathcal R,\eta,\alpha)=(0.302923,0.410877,0.286200)$. At the reference KN threshold frequency, $M\Omega=0.53421883$, the same RN hole gives $(0.009598,0.211437,0.778965)$. Holding $Q/M=Q_{\rm EP}/M$ instead gives $M\kappa_s=0.179083$ for the nonrotating hole and $(0.009629,0.195713,0.794657)$ at this same frequency. The latter comparison keeps charge fixed while rotation and surface gravity change.

As a check on the parity transformation, we also integrate the even-parity potentials directly~\cite[Eq.~(9)]{OuldElHadj:2021fqi},
\begin{equation}
 V_j^{\rm e}=V_j^{\rm o}+2q_j\frac{\dd}{\dd r_*}
    \left[\frac{f_{\rm RN}}{r(q_j+\Lambda r)}\right].
\end{equation}
At both matched-surface-gravity evaluations above, at the fixed-charge comparison and at the benchmark in Appendix~\ref{app:checks}, the fine-grid complex reflection coefficients inferred from odd parity agree with those calculated in even parity to within $1.1\times10^{-12}$ in absolute value. Recombining the independently integrated parities changes each circular-wave flux fraction by less than $5\times10^{-13}$. These comparisons test the parity phase and the recombination at finite frequency in spherical symmetry.

\bibliography{references}

\begin{thebibliography}{67}%
\makeatletter
\providecommand \@ifxundefined [1]{%
 \@ifx{#1\undefined}
}%
\providecommand \@ifnum [1]{%
 \ifnum #1\expandafter \@firstoftwo
 \else \expandafter \@secondoftwo
 \fi
}%
\providecommand \@ifx [1]{%
 \ifx #1\expandafter \@firstoftwo
 \else \expandafter \@secondoftwo
 \fi
}%
\providecommand \natexlab [1]{#1}%
\providecommand \enquote  [1]{``#1''}%
\providecommand \bibnamefont  [1]{#1}%
\providecommand \bibfnamefont [1]{#1}%
\providecommand \citenamefont [1]{#1}%
\providecommand \href@noop [0]{\@secondoftwo}%
\providecommand \href [0]{\begingroup \@sanitize@url \@href}%
\providecommand \@href[1]{\@@startlink{#1}\@@href}%
\providecommand \@@href[1]{\endgroup#1\@@endlink}%
\providecommand \@sanitize@url [0]{\catcode `\\12\catcode `\$12\catcode
  `\&12\catcode `\#12\catcode `\^12\catcode `\_12\catcode `\%12\relax}%
\providecommand \@@startlink[1]{}%
\providecommand \@@endlink[0]{}%
\providecommand \url  [0]{\begingroup\@sanitize@url \@url }%
\providecommand \@url [1]{\endgroup\@href {#1}{\urlprefix }}%
\providecommand \urlprefix  [0]{URL }%
\providecommand \Eprint [0]{\href }%
\providecommand \doibase [0]{https://doi.org/}%
\providecommand \selectlanguage [0]{\@gobble}%
\providecommand \bibinfo  [0]{\@secondoftwo}%
\providecommand \bibfield  [0]{\@secondoftwo}%
\providecommand \translation [1]{[#1]}%
\providecommand \BibitemOpen [0]{}%
\providecommand \bibitemStop [0]{}%
\providecommand \bibitemNoStop [0]{.\EOS\space}%
\providecommand \EOS [0]{\spacefactor3000\relax}%
\providecommand \BibitemShut  [1]{\csname bibitem#1\endcsname}%
\let\auto@bib@innerbib\@empty
\bibitem [{\citenamefont {Boughn}(1975)}]{Boughn:1975qf}%
  \BibitemOpen
  \bibfield  {author} {\bibinfo {author} {\bibfnamefont {S.}~\bibnamefont
  {Boughn}},\ }\bibfield  {title} {\bibinfo {title} {Electromagnetic radiation
  induced by a gravitational wave},\ }\href
  {https://doi.org/10.1103/PhysRevD.11.248} {\bibfield  {journal} {\bibinfo
  {journal} {Phys. Rev. D}\ }\textbf {\bibinfo {volume} {11}},\ \bibinfo
  {pages} {248} (\bibinfo {year} {1975})}\BibitemShut {NoStop}%
\bibitem [{\citenamefont {Gerlach}(1974)}]{Gerlach:1974zz}%
  \BibitemOpen
  \bibfield  {author} {\bibinfo {author} {\bibfnamefont {U.~H.}\ \bibnamefont
  {Gerlach}},\ }\bibfield  {title} {\bibinfo {title} {{Beat Frequency
  Oscillations near Charged Black Holes and Other Electrovacuum Geometries}},\
  }\href {https://doi.org/10.1103/PhysRevLett.32.1023} {\bibfield  {journal}
  {\bibinfo  {journal} {Phys. Rev. Lett.}\ }\textbf {\bibinfo {volume} {32}},\
  \bibinfo {pages} {1023} (\bibinfo {year} {1974})}\BibitemShut {NoStop}%
\bibitem [{\citenamefont {Chitre}(1975)}]{Chitre:1975ex}%
  \BibitemOpen
  \bibfield  {author} {\bibinfo {author} {\bibfnamefont {D.~M.}\ \bibnamefont
  {Chitre}},\ }\bibfield  {title} {\bibinfo {title} {{Electromagnetic Radiation
  Generated by Gravitational Perturbations of a Charged Rotating Black Hole}},\
  }\href {https://doi.org/10.1103/PhysRevD.11.760} {\bibfield  {journal}
  {\bibinfo  {journal} {Phys. Rev. D}\ }\textbf {\bibinfo {volume} {11}},\
  \bibinfo {pages} {760} (\bibinfo {year} {1975})}\BibitemShut {NoStop}%
\bibitem [{\citenamefont {Teukolsky}\ and\ \citenamefont
  {Press}(1974)}]{Teukolsky:1974yv}%
  \BibitemOpen
  \bibfield  {author} {\bibinfo {author} {\bibfnamefont {S.~A.}\ \bibnamefont
  {Teukolsky}}\ and\ \bibinfo {author} {\bibfnamefont {W.~H.}\ \bibnamefont
  {Press}},\ }\bibfield  {title} {\bibinfo {title} {{Perturbations of a
  rotating black hole. III - Interaction of the hole with gravitational and
  electromagnetic radiation}},\ }\href {https://doi.org/10.1086/153180}
  {\bibfield  {journal} {\bibinfo  {journal} {Astrophys. J.}\ }\textbf
  {\bibinfo {volume} {193}},\ \bibinfo {pages} {443} (\bibinfo {year}
  {1974})}\BibitemShut {NoStop}%
\bibitem [{\citenamefont {Brito}\ \emph {et~al.}(2015)\citenamefont {Brito},
  \citenamefont {Cardoso},\ and\ \citenamefont {Pani}}]{Brito:2015oca}%
  \BibitemOpen
  \bibfield  {author} {\bibinfo {author} {\bibfnamefont {R.}~\bibnamefont
  {Brito}}, \bibinfo {author} {\bibfnamefont {V.}~\bibnamefont {Cardoso}},\
  and\ \bibinfo {author} {\bibfnamefont {P.}~\bibnamefont {Pani}},\ }\bibfield
  {title} {\bibinfo {title} {{Superradiance}: {New Frontiers in Black Hole
  Physics}},\ }\href {https://doi.org/10.1007/978-3-319-19000-6} {\bibfield
  {journal} {\bibinfo  {journal} {Lect. Notes Phys.}\ }\textbf {\bibinfo
  {volume} {906}},\ \bibinfo {pages} {pp.1} (\bibinfo {year} {2015})},\ \Eprint
  {https://arxiv.org/abs/1501.06570} {arXiv:1501.06570 [gr-qc]} \BibitemShut
  {NoStop}%
\bibitem [{\citenamefont {Moncrief}(1974{\natexlab{a}})}]{Moncrief:1974gw}%
  \BibitemOpen
  \bibfield  {author} {\bibinfo {author} {\bibfnamefont {V.}~\bibnamefont
  {Moncrief}},\ }\bibfield  {title} {\bibinfo {title} {{Odd-parity stability of
  a Reissner-Nordstrom black hole}},\ }\href
  {https://doi.org/10.1103/PhysRevD.9.2707} {\bibfield  {journal} {\bibinfo
  {journal} {Phys. Rev. D}\ }\textbf {\bibinfo {volume} {9}},\ \bibinfo {pages}
  {2707} (\bibinfo {year} {1974}{\natexlab{a}})}\BibitemShut {NoStop}%
\bibitem [{\citenamefont {Moncrief}(1974{\natexlab{b}})}]{Moncrief:1974ng}%
  \BibitemOpen
  \bibfield  {author} {\bibinfo {author} {\bibfnamefont {V.}~\bibnamefont
  {Moncrief}},\ }\bibfield  {title} {\bibinfo {title} {{Stability of
  Reissner-Nordstrom black holes}},\ }\href
  {https://doi.org/10.1103/PhysRevD.10.1057} {\bibfield  {journal} {\bibinfo
  {journal} {Phys. Rev. D}\ }\textbf {\bibinfo {volume} {10}},\ \bibinfo
  {pages} {1057} (\bibinfo {year} {1974}{\natexlab{b}})}\BibitemShut {NoStop}%
\bibitem [{\citenamefont {Moncrief}(1975)}]{Moncrief:1975sb}%
  \BibitemOpen
  \bibfield  {author} {\bibinfo {author} {\bibfnamefont {V.}~\bibnamefont
  {Moncrief}},\ }\bibfield  {title} {\bibinfo {title} {{Gauge-invariant
  perturbations of Reissner-Nordstrom black holes}},\ }\href
  {https://doi.org/10.1103/PhysRevD.12.1526} {\bibfield  {journal} {\bibinfo
  {journal} {Phys. Rev. D}\ }\textbf {\bibinfo {volume} {12}},\ \bibinfo
  {pages} {1526} (\bibinfo {year} {1975})}\BibitemShut {NoStop}%
\bibitem [{\citenamefont {Chandrasekhar}(1979)}]{Chandrasekhar:1979iz}%
  \BibitemOpen
  \bibfield  {author} {\bibinfo {author} {\bibfnamefont {S.}~\bibnamefont
  {Chandrasekhar}},\ }\bibfield  {title} {\bibinfo {title} {{ON THE EQUATIONS
  GOVERNING THE PERTURBATIONS OF THE REISSNER-NORDSTROM BLACK HOLE}},\ }\href
  {https://doi.org/10.1098/rspa.1979.0028} {\bibfield  {journal} {\bibinfo
  {journal} {Proc. Roy. Soc. Lond. A}\ }\textbf {\bibinfo {volume} {365}},\
  \bibinfo {pages} {453} (\bibinfo {year} {1979})}\BibitemShut {NoStop}%
\bibitem [{\citenamefont {Olson}\ and\ \citenamefont
  {Unruh}(1974)}]{Olson:1974nk}%
  \BibitemOpen
  \bibfield  {author} {\bibinfo {author} {\bibfnamefont {D.~W.}\ \bibnamefont
  {Olson}}\ and\ \bibinfo {author} {\bibfnamefont {W.~G.}\ \bibnamefont
  {Unruh}},\ }\bibfield  {title} {\bibinfo {title} {{Conversion of
  electromagnetic to gravitational radiation by scattering from a charged black
  hole}},\ }\href {https://doi.org/10.1103/PhysRevLett.33.1116} {\bibfield
  {journal} {\bibinfo  {journal} {Phys. Rev. Lett.}\ }\textbf {\bibinfo
  {volume} {33}},\ \bibinfo {pages} {1116} (\bibinfo {year}
  {1974})}\BibitemShut {NoStop}%
\bibitem [{\citenamefont {Crispino}\ \emph {et~al.}(2009)\citenamefont
  {Crispino}, \citenamefont {Higuchi},\ and\ \citenamefont
  {Oliveira}}]{Crispino:2009zza}%
  \BibitemOpen
  \bibfield  {author} {\bibinfo {author} {\bibfnamefont {L.~C.~B.}\
  \bibnamefont {Crispino}}, \bibinfo {author} {\bibfnamefont {A.}~\bibnamefont
  {Higuchi}},\ and\ \bibinfo {author} {\bibfnamefont {E.~S.}\ \bibnamefont
  {Oliveira}},\ }\bibfield  {title} {\bibinfo {title} {Electromagnetic
  absorption cross section of {Reissner--Nordstr{\"o}m} black holes
  revisited},\ }\href {https://doi.org/10.1103/PhysRevD.80.104026} {\bibfield
  {journal} {\bibinfo  {journal} {Phys. Rev. D}\ }\textbf {\bibinfo {volume}
  {80}},\ \bibinfo {pages} {104026} (\bibinfo {year} {2009})}\BibitemShut
  {NoStop}%
\bibitem [{\citenamefont {Crispino}\ \emph {et~al.}(2015)\citenamefont
  {Crispino}, \citenamefont {Dolan}, \citenamefont {Higuchi},\ and\
  \citenamefont {de~Oliveira}}]{Crispino:2015gua}%
  \BibitemOpen
  \bibfield  {author} {\bibinfo {author} {\bibfnamefont {L.~C.~B.}\
  \bibnamefont {Crispino}}, \bibinfo {author} {\bibfnamefont {S.~R.}\
  \bibnamefont {Dolan}}, \bibinfo {author} {\bibfnamefont {A.}~\bibnamefont
  {Higuchi}},\ and\ \bibinfo {author} {\bibfnamefont {E.~S.}\ \bibnamefont
  {de~Oliveira}},\ }\bibfield  {title} {\bibinfo {title} {{Scattering from
  charged black holes and supergravity}},\ }\href
  {https://doi.org/10.1103/PhysRevD.92.084056} {\bibfield  {journal} {\bibinfo
  {journal} {Phys. Rev. D}\ }\textbf {\bibinfo {volume} {92}},\ \bibinfo
  {pages} {084056} (\bibinfo {year} {2015})},\ \Eprint
  {https://arxiv.org/abs/1507.03993} {arXiv:1507.03993 [gr-qc]} \BibitemShut
  {NoStop}%
\bibitem [{\citenamefont {Matzner}(1976)}]{Matzner:1976kj}%
  \BibitemOpen
  \bibfield  {author} {\bibinfo {author} {\bibfnamefont {R.~A.}\ \bibnamefont
  {Matzner}},\ }\bibfield  {title} {\bibinfo {title} {{Low Frequency Limit
  Conversion Cross-Sections for Charged Black Holes}},\ }\href
  {https://doi.org/10.1103/PhysRevD.14.3274} {\bibfield  {journal} {\bibinfo
  {journal} {Phys. Rev. D}\ }\textbf {\bibinfo {volume} {14}},\ \bibinfo
  {pages} {3274} (\bibinfo {year} {1976})}\BibitemShut {NoStop}%
\bibitem [{\citenamefont {Fabbri}(1977)}]{Fabbri:1977ux}%
  \BibitemOpen
  \bibfield  {author} {\bibinfo {author} {\bibfnamefont {R.}~\bibnamefont
  {Fabbri}},\ }\bibfield  {title} {\bibinfo {title} {{Electromagnetic and
  Gravitational Waves in the Background of a Reissner-Nordstrom Black Hole}},\
  }\href {https://doi.org/10.1007/BF02728215} {\bibfield  {journal} {\bibinfo
  {journal} {Nuovo Cim. B}\ }\textbf {\bibinfo {volume} {40}},\ \bibinfo
  {pages} {311} (\bibinfo {year} {1977})}\BibitemShut {NoStop}%
\bibitem [{\citenamefont {Breuer}\ \emph {et~al.}(1981)\citenamefont {Breuer},
  \citenamefont {Rosenbaum}, \citenamefont {Ryan},\ and\ \citenamefont
  {Matzner}}]{Breuer:1981kd}%
  \BibitemOpen
  \bibfield  {author} {\bibinfo {author} {\bibfnamefont {R.~A.}\ \bibnamefont
  {Breuer}}, \bibinfo {author} {\bibfnamefont {M.}~\bibnamefont {Rosenbaum}},
  \bibinfo {author} {\bibfnamefont {M.~P.}\ \bibnamefont {Ryan}},\ and\
  \bibinfo {author} {\bibfnamefont {R.~A.}\ \bibnamefont {Matzner}},\
  }\bibfield  {title} {\bibinfo {title} {{GRAVITATIONAL ELECTROMAGNETIC
  CONVERSION SCATTERING ON FIXED CHARGES IN THE BORN APPROXIMATION}},\ }\href
  {https://doi.org/10.1103/PhysRevD.23.305} {\bibfield  {journal} {\bibinfo
  {journal} {Phys. Rev. D}\ }\textbf {\bibinfo {volume} {23}},\ \bibinfo
  {pages} {305} (\bibinfo {year} {1981})}\BibitemShut {NoStop}%
\bibitem [{\citenamefont {Gunter}(1980)}]{Gunter:1980conversion}%
  \BibitemOpen
  \bibfield  {author} {\bibinfo {author} {\bibfnamefont {D.~L.}\ \bibnamefont
  {Gunter}},\ }\bibfield  {title} {\bibinfo {title} {A study of the coupled
  gravitational and electromagnetic perturbations to the
  {Reissner--Nordstr{\"o}m} black hole: the scattering matrix, energy
  conversion, and quasi-normal modes},\ }\href
  {https://doi.org/10.1098/rsta.1980.0190} {\bibfield  {journal} {\bibinfo
  {journal} {Philos. Trans. R. Soc. Lond. A}\ }\textbf {\bibinfo {volume}
  {296}},\ \bibinfo {pages} {497} (\bibinfo {year} {1980})}\BibitemShut
  {NoStop}%
\bibitem [{\citenamefont {Ould El~Hadj}\ and\ \citenamefont
  {Dolan}(2022)}]{OuldElHadj:2021fqi}%
  \BibitemOpen
  \bibfield  {author} {\bibinfo {author} {\bibfnamefont {M.}~\bibnamefont {Ould
  El~Hadj}}\ and\ \bibinfo {author} {\bibfnamefont {S.~R.}\ \bibnamefont
  {Dolan}},\ }\bibfield  {title} {\bibinfo {title} {{Conversion of
  electromagnetic and gravitational waves by a charged black hole}},\ }\href
  {https://doi.org/10.1103/PhysRevD.106.044002} {\bibfield  {journal} {\bibinfo
   {journal} {Phys. Rev. D}\ }\textbf {\bibinfo {volume} {106}},\ \bibinfo
  {pages} {044002} (\bibinfo {year} {2022})},\ \Eprint
  {https://arxiv.org/abs/2106.09731} {arXiv:2106.09731 [gr-qc]} \BibitemShut
  {NoStop}%
\bibitem [{\citenamefont {Ould El~Hadj}(2023)}]{OuldElHadj:2023anu}%
  \BibitemOpen
  \bibfield  {author} {\bibinfo {author} {\bibfnamefont {M.}~\bibnamefont {Ould
  El~Hadj}},\ }\bibfield  {title} {\bibinfo {title} {{Scattering and conversion
  of electromagnetic and gravitational waves by Reissner-Nordstr{\"o}m black
  holes: The Regge pole description}},\ }\href
  {https://doi.org/10.1103/PhysRevD.107.104051} {\bibfield  {journal} {\bibinfo
   {journal} {Phys. Rev. D}\ }\textbf {\bibinfo {volume} {107}},\ \bibinfo
  {pages} {104051} (\bibinfo {year} {2023})},\ \Eprint
  {https://arxiv.org/abs/2303.12656} {arXiv:2303.12656 [gr-qc]} \BibitemShut
  {NoStop}%
\bibitem [{\citenamefont {Sibgatullin}(1974)}]{Sibgatullin:1974jq}%
  \BibitemOpen
  \bibfield  {author} {\bibinfo {author} {\bibfnamefont {N.~R.}\ \bibnamefont
  {Sibgatullin}},\ }\bibfield  {title} {\bibinfo {title} {The interaction of
  short gravitational waves with electromagnetic waves in arbitrary external
  electromagnetic fields},\ }\href
  {https://jetp.ras.ru/cgi-bin/dn/e_039_04_0579.pdf} {\bibfield  {journal}
  {\bibinfo  {journal} {Sov. Phys. JETP}\ }\textbf {\bibinfo {volume} {39}},\
  \bibinfo {pages} {579} (\bibinfo {year} {1974})}\BibitemShut {NoStop}%
\bibitem [{\citenamefont {Zheng}(2026)}]{Zheng:2026tcb}%
  \BibitemOpen
  \bibfield  {author} {\bibinfo {author} {\bibfnamefont {Q.}~\bibnamefont
  {Zheng}},\ }\bibfield  {title} {\bibinfo {title} {{Graviton photoproduction
  by a Kerr-Newman black hole with worldline EFT}},\ }\href
  {https://doi.org/10.1103/12ds-mwmj} {\bibfield  {journal} {\bibinfo
  {journal} {Phys. Rev. D}\ }\textbf {\bibinfo {volume} {114}},\ \bibinfo
  {pages} {025003} (\bibinfo {year} {2026})},\ \bibinfo {note} {[Erratum:
  Phys.Rev.D 114, 109902 (2026)]},\ \Eprint {https://arxiv.org/abs/2601.00980}
  {arXiv:2601.00980 [hep-th]} \BibitemShut {NoStop}%
\bibitem [{\citenamefont {Dudley}\ and\ \citenamefont
  {Finley}(1977)}]{Dudley:1977zz}%
  \BibitemOpen
  \bibfield  {author} {\bibinfo {author} {\bibfnamefont {A.~L.}\ \bibnamefont
  {Dudley}}\ and\ \bibinfo {author} {\bibfnamefont {J.~D.}\ \bibnamefont
  {Finley}},\ }\bibfield  {title} {\bibinfo {title} {{Separation of Wave
  Equations for Perturbations of General Type-D Space-Times}},\ }\href
  {https://doi.org/10.1103/PhysRevLett.38.1505} {\bibfield  {journal} {\bibinfo
   {journal} {Phys. Rev. Lett.}\ }\textbf {\bibinfo {volume} {38}},\ \bibinfo
  {pages} {1505} (\bibinfo {year} {1977})}\BibitemShut {NoStop}%
\bibitem [{\citenamefont {Pani}\ \emph {et~al.}(2013)\citenamefont {Pani},
  \citenamefont {Berti},\ and\ \citenamefont {Gualtieri}}]{Pani:2013wsa}%
  \BibitemOpen
  \bibfield  {author} {\bibinfo {author} {\bibfnamefont {P.}~\bibnamefont
  {Pani}}, \bibinfo {author} {\bibfnamefont {E.}~\bibnamefont {Berti}},\ and\
  \bibinfo {author} {\bibfnamefont {L.}~\bibnamefont {Gualtieri}},\ }\bibfield
  {title} {\bibinfo {title} {{Scalar, Electromagnetic and Gravitational
  Perturbations of Kerr-Newman Black Holes in the Slow-Rotation Limit}},\
  }\href {https://doi.org/10.1103/PhysRevD.88.064048} {\bibfield  {journal}
  {\bibinfo  {journal} {Phys. Rev. D}\ }\textbf {\bibinfo {volume} {88}},\
  \bibinfo {pages} {064048} (\bibinfo {year} {2013})},\ \Eprint
  {https://arxiv.org/abs/1307.7315} {arXiv:1307.7315 [gr-qc]} \BibitemShut
  {NoStop}%
\bibitem [{\citenamefont {Mark}\ \emph {et~al.}(2015)\citenamefont {Mark},
  \citenamefont {Yang}, \citenamefont {Zimmerman},\ and\ \citenamefont
  {Chen}}]{Mark:2014aja}%
  \BibitemOpen
  \bibfield  {author} {\bibinfo {author} {\bibfnamefont {Z.}~\bibnamefont
  {Mark}}, \bibinfo {author} {\bibfnamefont {H.}~\bibnamefont {Yang}}, \bibinfo
  {author} {\bibfnamefont {A.}~\bibnamefont {Zimmerman}},\ and\ \bibinfo
  {author} {\bibfnamefont {Y.}~\bibnamefont {Chen}},\ }\bibfield  {title}
  {\bibinfo {title} {{Quasinormal modes of weakly charged Kerr-Newman
  spacetimes}},\ }\href {https://doi.org/10.1103/PhysRevD.91.044025} {\bibfield
   {journal} {\bibinfo  {journal} {Phys. Rev. D}\ }\textbf {\bibinfo {volume}
  {91}},\ \bibinfo {pages} {044025} (\bibinfo {year} {2015})},\ \Eprint
  {https://arxiv.org/abs/1409.5800} {arXiv:1409.5800 [gr-qc]} \BibitemShut
  {NoStop}%
\bibitem [{\citenamefont {Pombo}(2026)}]{Pombo:2026xsj}%
  \BibitemOpen
  \bibfield  {author} {\bibinfo {author} {\bibfnamefont {A.~M.}\ \bibnamefont
  {Pombo}},\ }\bibfield  {title} {\bibinfo {title} {{Coupled by design:
  computing Kerr-Newman quasinormal modes with a hybrid SpectralPINN solver}},\
  }\href {https://doi.org/10.1088/1475-7516/2026/09/076} {\bibfield  {journal}
  {\bibinfo  {journal} {JCAP}\ }\textbf {\bibinfo {volume} {2026}}\bibfield
  {number} {\bibinfo  {number} { (09)},\ \bibinfo {pages} {076}},\ }\Eprint
  {https://arxiv.org/abs/2607.14216} {arXiv:2607.14216 [gr-qc]} \BibitemShut
  {NoStop}%
\bibitem [{\citenamefont {Hintz}(2026)}]{Hintz:2026jiw}%
  \BibitemOpen
  \bibfield  {author} {\bibinfo {author} {\bibfnamefont {P.}~\bibnamefont
  {Hintz}},\ }\href@noop {} {\bibinfo {title} {{Perturbations of Kerr-Newman
  black holes: separation and mode stability}}} (\bibinfo {year} {2026}),\
  \Eprint {https://arxiv.org/abs/2609.33661} {arXiv:2609.33661 [gr-qc]}
  \BibitemShut {NoStop}%
\bibitem [{\citenamefont {Destounis}\ \emph {et~al.}(2026)\citenamefont
  {Destounis}, \citenamefont {Cardoso},\ and\ \citenamefont
  {Hintz}}]{Destounis:2026ljd}%
  \BibitemOpen
  \bibfield  {author} {\bibinfo {author} {\bibfnamefont {K.}~\bibnamefont
  {Destounis}}, \bibinfo {author} {\bibfnamefont {V.}~\bibnamefont {Cardoso}},\
  and\ \bibinfo {author} {\bibfnamefont {P.}~\bibnamefont {Hintz}},\
  }\href@noop {} {\bibinfo {title} {{The quasinormal modes of Kerr-Newman black
  holes: a separated approach}}} (\bibinfo {year} {2026}),\ \Eprint
  {https://arxiv.org/abs/2610.07142} {arXiv:2610.07142 [gr-qc]} \BibitemShut
  {NoStop}%
\bibitem [{\citenamefont {Motohashi}(2026)}]{Motohashi:2026wac}%
  \BibitemOpen
  \bibfield  {author} {\bibinfo {author} {\bibfnamefont {H.}~\bibnamefont
  {Motohashi}},\ }\href@noop {} {\bibinfo {title} {{Charge-regular formulation
  and radiative amplitudes of Kerr-Newman perturbations}}} (\bibinfo {year}
  {2026}),\ \Eprint {https://arxiv.org/abs/2610.10529} {arXiv:2610.10529
  [gr-qc]} \BibitemShut {NoStop}%
\bibitem [{\citenamefont {Dias}\ \emph {et~al.}(2015)\citenamefont {Dias},
  \citenamefont {Godazgar},\ and\ \citenamefont {Santos}}]{Dias:2015wqa}%
  \BibitemOpen
  \bibfield  {author} {\bibinfo {author} {\bibfnamefont {O.~J.~C.}\
  \bibnamefont {Dias}}, \bibinfo {author} {\bibfnamefont {M.}~\bibnamefont
  {Godazgar}},\ and\ \bibinfo {author} {\bibfnamefont {J.~E.}\ \bibnamefont
  {Santos}},\ }\bibfield  {title} {\bibinfo {title} {{Linear Mode Stability of
  the Kerr-Newman Black Hole and Its Quasinormal Modes}},\ }\href
  {https://doi.org/10.1103/PhysRevLett.114.151101} {\bibfield  {journal}
  {\bibinfo  {journal} {Phys. Rev. Lett.}\ }\textbf {\bibinfo {volume} {114}},\
  \bibinfo {pages} {151101} (\bibinfo {year} {2015})},\ \Eprint
  {https://arxiv.org/abs/1501.04625} {arXiv:1501.04625 [gr-qc]} \BibitemShut
  {NoStop}%
\bibitem [{\citenamefont {Dias}\ \emph {et~al.}(2022)\citenamefont {Dias},
  \citenamefont {Godazgar},\ and\ \citenamefont {Santos}}]{Dias:2022oqm}%
  \BibitemOpen
  \bibfield  {author} {\bibinfo {author} {\bibfnamefont {O.~J.~C.}\
  \bibnamefont {Dias}}, \bibinfo {author} {\bibfnamefont {M.}~\bibnamefont
  {Godazgar}},\ and\ \bibinfo {author} {\bibfnamefont {J.~E.}\ \bibnamefont
  {Santos}},\ }\bibfield  {title} {\bibinfo {title} {{Eigenvalue repulsions and
  quasinormal mode spectra of Kerr-Newman: an extended study}},\ }\href
  {https://doi.org/10.1007/JHEP07(2022)076} {\bibfield  {journal} {\bibinfo
  {journal} {JHEP}\ }\textbf {\bibinfo {volume} {2022}}\bibfield  {number}
  {\bibinfo  {number} { (07)},\ \bibinfo {pages} {076}},\ }\Eprint
  {https://arxiv.org/abs/2205.13072} {arXiv:2205.13072 [gr-qc]} \BibitemShut
  {NoStop}%
\bibitem [{\citenamefont {Arcos}\ \emph {et~al.}(2026)\citenamefont {Arcos},
  \citenamefont {P{\'e}rez},\ and\ \citenamefont {Sopuerta}}]{Arcos:2026eis}%
  \BibitemOpen
  \bibfield  {author} {\bibinfo {author} {\bibfnamefont {M.~M.}\ \bibnamefont
  {Arcos}}, \bibinfo {author} {\bibfnamefont {A.~T.}\ \bibnamefont
  {P{\'e}rez}},\ and\ \bibinfo {author} {\bibfnamefont {C.~F.}\ \bibnamefont
  {Sopuerta}},\ }\href@noop {} {\bibinfo {title} {{Exceptional points and
  hysteresis in Kerr-Newman quasi-normal modes}}} (\bibinfo {year} {2026}),\
  \Eprint {https://arxiv.org/abs/2610.30049} {arXiv:2610.30049 [gr-qc]}
  \BibitemShut {NoStop}%
\bibitem [{\citenamefont {Zhao}\ and\ \citenamefont {Zi}(2026)}]{Zhao:2026nce}%
  \BibitemOpen
  \bibfield  {author} {\bibinfo {author} {\bibfnamefont {J.-K.}\ \bibnamefont
  {Zhao}}\ and\ \bibinfo {author} {\bibfnamefont {T.}~\bibnamefont {Zi}},\
  }\href@noop {} {\bibinfo {title} {{Excitation factors and exceptional points
  of Kerr--Newman quasinormal modes}}} (\bibinfo {year} {2026}),\ \Eprint
  {https://arxiv.org/abs/2611.05201} {arXiv:2611.05201 [gr-qc]} \BibitemShut
  {NoStop}%
\bibitem [{\citenamefont {Destounis}(2026{\natexlab{a}})}]{Destounis:2026qne}%
  \BibitemOpen
  \bibfield  {author} {\bibinfo {author} {\bibfnamefont {K.}~\bibnamefont
  {Destounis}},\ }\href@noop {} {\bibinfo {title} {{Quasinormal-mode
  encounters: Pseudospectra near Kerr--Newman exceptional points}}} (\bibinfo
  {year} {2026}{\natexlab{a}}),\ \Eprint {https://arxiv.org/abs/2610.40323}
  {arXiv:2610.40323 [gr-qc]} \BibitemShut {NoStop}%
\bibitem [{\citenamefont {Oshita}\ \emph {et~al.}(2025)\citenamefont {Oshita},
  \citenamefont {Berti},\ and\ \citenamefont {Cardoso}}]{Oshita:2025ibu}%
  \BibitemOpen
  \bibfield  {author} {\bibinfo {author} {\bibfnamefont {N.}~\bibnamefont
  {Oshita}}, \bibinfo {author} {\bibfnamefont {E.}~\bibnamefont {Berti}},\ and\
  \bibinfo {author} {\bibfnamefont {V.}~\bibnamefont {Cardoso}},\ }\bibfield
  {title} {\bibinfo {title} {{Unstable Chords and Destructive Resonant
  Excitation of Black Hole Quasinormal Modes}},\ }\href
  {https://doi.org/10.1103/ht2n-vvvh} {\bibfield  {journal} {\bibinfo
  {journal} {Phys. Rev. Lett.}\ }\textbf {\bibinfo {volume} {135}},\ \bibinfo
  {pages} {031401} (\bibinfo {year} {2025})},\ \Eprint
  {https://arxiv.org/abs/2503.21276} {arXiv:2503.21276 [gr-qc]} \BibitemShut
  {NoStop}%
\bibitem [{\citenamefont {Morikawa}\ \emph {et~al.}(2026)\citenamefont
  {Morikawa}, \citenamefont {Ogawa},\ and\ \citenamefont
  {Hirose}}]{Morikawa:2026fzn}%
  \BibitemOpen
  \bibfield  {author} {\bibinfo {author} {\bibfnamefont {O.}~\bibnamefont
  {Morikawa}}, \bibinfo {author} {\bibfnamefont {S.}~\bibnamefont {Ogawa}},\
  and\ \bibinfo {author} {\bibfnamefont {T.}~\bibnamefont {Hirose}},\
  }\href@noop {} {\bibinfo {title} {{Riesz--Laurent representation of
  black-hole scattering and sourced response at exceptional points}}} (\bibinfo
  {year} {2026}),\ \Eprint {https://arxiv.org/abs/2608.14752} {arXiv:2608.14752
  [gr-qc]} \BibitemShut {NoStop}%
\bibitem [{\citenamefont {Cheung}\ \emph {et~al.}(2022)\citenamefont {Cheung},
  \citenamefont {Destounis}, \citenamefont {Macedo}, \citenamefont {Berti},\
  and\ \citenamefont {Cardoso}}]{Cheung:2021bol}%
  \BibitemOpen
  \bibfield  {author} {\bibinfo {author} {\bibfnamefont {M.~H.-Y.}\
  \bibnamefont {Cheung}}, \bibinfo {author} {\bibfnamefont {K.}~\bibnamefont
  {Destounis}}, \bibinfo {author} {\bibfnamefont {R.~P.}\ \bibnamefont
  {Macedo}}, \bibinfo {author} {\bibfnamefont {E.}~\bibnamefont {Berti}},\ and\
  \bibinfo {author} {\bibfnamefont {V.}~\bibnamefont {Cardoso}},\ }\bibfield
  {title} {\bibinfo {title} {{Destabilizing the Fundamental Mode of Black
  Holes: The Elephant and the Flea}},\ }\href
  {https://doi.org/10.1103/PhysRevLett.128.111103} {\bibfield  {journal}
  {\bibinfo  {journal} {Phys. Rev. Lett.}\ }\textbf {\bibinfo {volume} {128}},\
  \bibinfo {pages} {111103} (\bibinfo {year} {2022})},\ \Eprint
  {https://arxiv.org/abs/2111.05415} {arXiv:2111.05415 [gr-qc]} \BibitemShut
  {NoStop}%
\bibitem [{\citenamefont {Rosato}\ \emph {et~al.}(2024)\citenamefont {Rosato},
  \citenamefont {Destounis},\ and\ \citenamefont {Pani}}]{Rosato:2024arw}%
  \BibitemOpen
  \bibfield  {author} {\bibinfo {author} {\bibfnamefont {R.~F.}\ \bibnamefont
  {Rosato}}, \bibinfo {author} {\bibfnamefont {K.}~\bibnamefont {Destounis}},\
  and\ \bibinfo {author} {\bibfnamefont {P.}~\bibnamefont {Pani}},\ }\bibfield
  {title} {\bibinfo {title} {{Ringdown stability: Graybody factors as stable
  gravitational-wave observables}},\ }\href
  {https://doi.org/10.1103/PhysRevD.110.L121501} {\bibfield  {journal}
  {\bibinfo  {journal} {Phys. Rev. D}\ }\textbf {\bibinfo {volume} {110}},\
  \bibinfo {pages} {L121501} (\bibinfo {year} {2024})},\ \Eprint
  {https://arxiv.org/abs/2406.01692} {arXiv:2406.01692 [gr-qc]} \BibitemShut
  {NoStop}%
\bibitem [{\citenamefont {Destounis}(2026{\natexlab{b}})}]{Destounis:2026ays}%
  \BibitemOpen
  \bibfield  {author} {\bibinfo {author} {\bibfnamefont {K.}~\bibnamefont
  {Destounis}},\ }\href@noop {} {\bibinfo {title} {{Spectral instability of
  charged scalar quasinormal modes and superradiance: Stabilizing the
  unstable}}} (\bibinfo {year} {2026}{\natexlab{b}}),\ \Eprint
  {https://arxiv.org/abs/2611.03070} {arXiv:2611.03070 [gr-qc]} \BibitemShut
  {NoStop}%
\bibitem [{\citenamefont {Newman}\ \emph {et~al.}(1965)\citenamefont {Newman},
  \citenamefont {Couch}, \citenamefont {Chinnapared}, \citenamefont {Exton},
  \citenamefont {Prakash},\ and\ \citenamefont {Torrence}}]{Newman:1965my}%
  \BibitemOpen
  \bibfield  {author} {\bibinfo {author} {\bibfnamefont {E.~T.}\ \bibnamefont
  {Newman}}, \bibinfo {author} {\bibfnamefont {E.}~\bibnamefont {Couch}},
  \bibinfo {author} {\bibfnamefont {K.}~\bibnamefont {Chinnapared}}, \bibinfo
  {author} {\bibfnamefont {A.}~\bibnamefont {Exton}}, \bibinfo {author}
  {\bibfnamefont {A.}~\bibnamefont {Prakash}},\ and\ \bibinfo {author}
  {\bibfnamefont {R.}~\bibnamefont {Torrence}},\ }\bibfield  {title} {\bibinfo
  {title} {{Metric of a Rotating, Charged Mass}},\ }\href
  {https://doi.org/10.1063/1.1704351} {\bibfield  {journal} {\bibinfo
  {journal} {J. Math. Phys.}\ }\textbf {\bibinfo {volume} {6}},\ \bibinfo
  {pages} {918} (\bibinfo {year} {1965})}\BibitemShut {NoStop}%
\bibitem [{\citenamefont {Hawking}\ and\ \citenamefont
  {Hartle}(1972)}]{Hawking:1972hy}%
  \BibitemOpen
  \bibfield  {author} {\bibinfo {author} {\bibfnamefont {S.~W.}\ \bibnamefont
  {Hawking}}\ and\ \bibinfo {author} {\bibfnamefont {J.~B.}\ \bibnamefont
  {Hartle}},\ }\bibfield  {title} {\bibinfo {title} {{Energy and angular
  momentum flow into a black hole}},\ }\href
  {https://doi.org/10.1007/BF01645515} {\bibfield  {journal} {\bibinfo
  {journal} {Commun. Math. Phys.}\ }\textbf {\bibinfo {volume} {27}},\ \bibinfo
  {pages} {283} (\bibinfo {year} {1972})}\BibitemShut {NoStop}%
\bibitem [{\citenamefont {Berens}\ \emph {et~al.}(2024)\citenamefont {Berens},
  \citenamefont {Gravely},\ and\ \citenamefont {Lupsasca}}]{Berens:2024czo}%
  \BibitemOpen
  \bibfield  {author} {\bibinfo {author} {\bibfnamefont {R.}~\bibnamefont
  {Berens}}, \bibinfo {author} {\bibfnamefont {T.}~\bibnamefont {Gravely}},\
  and\ \bibinfo {author} {\bibfnamefont {A.}~\bibnamefont {Lupsasca}},\
  }\bibfield  {title} {\bibinfo {title} {{Gravitational waves on Kerr black
  holes: I. Reconstruction of linearized metric perturbations}},\ }\href
  {https://doi.org/10.1088/1361-6382/ad6c9c} {\bibfield  {journal} {\bibinfo
  {journal} {Class. Quant. Grav.}\ }\textbf {\bibinfo {volume} {41}},\ \bibinfo
  {pages} {195004} (\bibinfo {year} {2024})},\ \Eprint
  {https://arxiv.org/abs/2403.20311} {arXiv:2403.20311 [gr-qc]} \BibitemShut
  {NoStop}%
\bibitem [{\citenamefont {Sorce}\ and\ \citenamefont
  {Wald}(2017)}]{Sorce:2017dst}%
  \BibitemOpen
  \bibfield  {author} {\bibinfo {author} {\bibfnamefont {J.}~\bibnamefont
  {Sorce}}\ and\ \bibinfo {author} {\bibfnamefont {R.~M.}\ \bibnamefont
  {Wald}},\ }\bibfield  {title} {\bibinfo {title} {{Gedanken experiments to
  destroy a black hole. II. Kerr-Newman black holes cannot be overcharged or
  overspun}},\ }\href {https://doi.org/10.1103/PhysRevD.96.104014} {\bibfield
  {journal} {\bibinfo  {journal} {Phys. Rev. D}\ }\textbf {\bibinfo {volume}
  {96}},\ \bibinfo {pages} {104014} (\bibinfo {year} {2017})},\ \Eprint
  {https://arxiv.org/abs/1707.05862} {arXiv:1707.05862 [gr-qc]} \BibitemShut
  {NoStop}%
\bibitem [{\citenamefont {Destounis}(2019)}]{Destounis:2019hca}%
  \BibitemOpen
  \bibfield  {author} {\bibinfo {author} {\bibfnamefont {K.}~\bibnamefont
  {Destounis}},\ }\bibfield  {title} {\bibinfo {title} {{Superradiant
  instability of charged scalar fields in higher-dimensional
  Reissner-Nordstr{\"o}m-de Sitter black holes}},\ }\href
  {https://doi.org/10.1103/PhysRevD.100.044054} {\bibfield  {journal} {\bibinfo
   {journal} {Phys. Rev. D}\ }\textbf {\bibinfo {volume} {100}},\ \bibinfo
  {pages} {044054} (\bibinfo {year} {2019})},\ \Eprint
  {https://arxiv.org/abs/1908.06117} {arXiv:1908.06117 [gr-qc]} \BibitemShut
  {NoStop}%
\bibitem [{\citenamefont {Mascher}\ \emph {et~al.}(2022)\citenamefont
  {Mascher}, \citenamefont {Destounis},\ and\ \citenamefont
  {Kokkotas}}]{Mascher:2022pku}%
  \BibitemOpen
  \bibfield  {author} {\bibinfo {author} {\bibfnamefont {G.}~\bibnamefont
  {Mascher}}, \bibinfo {author} {\bibfnamefont {K.}~\bibnamefont {Destounis}},\
  and\ \bibinfo {author} {\bibfnamefont {K.~D.}\ \bibnamefont {Kokkotas}},\
  }\bibfield  {title} {\bibinfo {title} {{Charged black holes in de Sitter
  space: Superradiant amplification of charged scalar waves and resonant
  hyperradiation}},\ }\href {https://doi.org/10.1103/PhysRevD.105.084052}
  {\bibfield  {journal} {\bibinfo  {journal} {Phys. Rev. D}\ }\textbf {\bibinfo
  {volume} {105}},\ \bibinfo {pages} {084052} (\bibinfo {year} {2022})},\
  \Eprint {https://arxiv.org/abs/2204.05335} {arXiv:2204.05335 [gr-qc]}
  \BibitemShut {NoStop}%
\bibitem [{\citenamefont {Destounis}\ \emph {et~al.}(2022)\citenamefont
  {Destounis}, \citenamefont {Mascher},\ and\ \citenamefont
  {Kokkotas}}]{Destounis:2022rpk}%
  \BibitemOpen
  \bibfield  {author} {\bibinfo {author} {\bibfnamefont {K.}~\bibnamefont
  {Destounis}}, \bibinfo {author} {\bibfnamefont {G.}~\bibnamefont {Mascher}},\
  and\ \bibinfo {author} {\bibfnamefont {K.~D.}\ \bibnamefont {Kokkotas}},\
  }\bibfield  {title} {\bibinfo {title} {{Dynamical behavior of the C-metric:
  Charged scalar fields, quasinormal modes, and superradiance}},\ }\href
  {https://doi.org/10.1103/PhysRevD.105.124058} {\bibfield  {journal} {\bibinfo
   {journal} {Phys. Rev. D}\ }\textbf {\bibinfo {volume} {105}},\ \bibinfo
  {pages} {124058} (\bibinfo {year} {2022})},\ \Eprint
  {https://arxiv.org/abs/2206.07794} {arXiv:2206.07794 [gr-qc]} \BibitemShut
  {NoStop}%
\bibitem [{\citenamefont {Gralla}\ and\ \citenamefont
  {Salamat}(2026)}]{Gralla:2026vmc}%
  \BibitemOpen
  \bibfield  {author} {\bibinfo {author} {\bibfnamefont {S.~E.}\ \bibnamefont
  {Gralla}}\ and\ \bibinfo {author} {\bibfnamefont {S.}~\bibnamefont
  {Salamat}},\ }\bibfield  {title} {\bibinfo {title} {{Amplification of metric
  perturbations by extremal horizons}},\ }\href
  {https://doi.org/10.1103/xx1c-wxj8} {\bibfield  {journal} {\bibinfo
  {journal} {Phys. Rev. D}\ }\textbf {\bibinfo {volume} {114}},\ \bibinfo
  {pages} {104040} (\bibinfo {year} {2026})},\ \Eprint
  {https://arxiv.org/abs/2608.23878} {arXiv:2608.23878 [gr-qc]} \BibitemShut
  {NoStop}%
\bibitem [{\citenamefont {Destounis}\ and\ \citenamefont
  {Duque}(2024)}]{Destounis:2023ruj}%
  \BibitemOpen
  \bibfield  {author} {\bibinfo {author} {\bibfnamefont {K.}~\bibnamefont
  {Destounis}}\ and\ \bibinfo {author} {\bibfnamefont {F.}~\bibnamefont
  {Duque}},\ }\bibfield  {title} {\bibinfo {title} {{Black-hole spectroscopy:
  quasinormal modes, ringdown stability and the pseudospectrum}},\ }in\ \href
  {https://doi.org/10.1007/978-3-031-55098-0_6} {\emph {\bibinfo {booktitle}
  {{Compact Objects in the Universe}}}},\ \bibinfo {editor} {edited by\
  \bibinfo {editor} {\bibfnamefont {E.}~\bibnamefont {Papantonopoulos}}\ and\
  \bibinfo {editor} {\bibfnamefont {N.}~\bibnamefont {Mavromatos}}}\ (\bibinfo
  {publisher} {Springer},\ \bibinfo {address} {Cham},\ \bibinfo {year} {2024})\
  pp.\ \bibinfo {pages} {155--202},\ \Eprint {https://arxiv.org/abs/2308.16227}
  {arXiv:2308.16227 [gr-qc]} \BibitemShut {NoStop}%
\bibitem [{\citenamefont {Destounis}\ \emph {et~al.}(2021)\citenamefont
  {Destounis}, \citenamefont {Macedo}, \citenamefont {Berti}, \citenamefont
  {Cardoso},\ and\ \citenamefont {Jaramillo}}]{Destounis:2021lum}%
  \BibitemOpen
  \bibfield  {author} {\bibinfo {author} {\bibfnamefont {K.}~\bibnamefont
  {Destounis}}, \bibinfo {author} {\bibfnamefont {R.~P.}\ \bibnamefont
  {Macedo}}, \bibinfo {author} {\bibfnamefont {E.}~\bibnamefont {Berti}},
  \bibinfo {author} {\bibfnamefont {V.}~\bibnamefont {Cardoso}},\ and\ \bibinfo
  {author} {\bibfnamefont {J.~L.}\ \bibnamefont {Jaramillo}},\ }\bibfield
  {title} {\bibinfo {title} {{Pseudospectrum of Reissner-Nordstr{\"o}m black
  holes: Quasinormal mode instability and universality}},\ }\href
  {https://doi.org/10.1103/PhysRevD.104.084091} {\bibfield  {journal} {\bibinfo
   {journal} {Phys. Rev. D}\ }\textbf {\bibinfo {volume} {104}},\ \bibinfo
  {pages} {084091} (\bibinfo {year} {2021})},\ \Eprint
  {https://arxiv.org/abs/2107.09673} {arXiv:2107.09673 [gr-qc]} \BibitemShut
  {NoStop}%
\bibitem [{\citenamefont {Destounis}\ \emph {et~al.}(2024)\citenamefont
  {Destounis}, \citenamefont {Boyanov},\ and\ \citenamefont
  {Panosso~Macedo}}]{Destounis:2023nmb}%
  \BibitemOpen
  \bibfield  {author} {\bibinfo {author} {\bibfnamefont {K.}~\bibnamefont
  {Destounis}}, \bibinfo {author} {\bibfnamefont {V.}~\bibnamefont {Boyanov}},\
  and\ \bibinfo {author} {\bibfnamefont {R.}~\bibnamefont {Panosso~Macedo}},\
  }\bibfield  {title} {\bibinfo {title} {{Pseudospectrum of de Sitter black
  holes}},\ }\href {https://doi.org/10.1103/PhysRevD.109.044023} {\bibfield
  {journal} {\bibinfo  {journal} {Phys. Rev. D}\ }\textbf {\bibinfo {volume}
  {109}},\ \bibinfo {pages} {044023} (\bibinfo {year} {2024})},\ \Eprint
  {https://arxiv.org/abs/2312.11630} {arXiv:2312.11630 [gr-qc]} \BibitemShut
  {NoStop}%
\bibitem [{\citenamefont {Boyanov}\ \emph {et~al.}(2024)\citenamefont
  {Boyanov}, \citenamefont {Cardoso}, \citenamefont {Destounis}, \citenamefont
  {Jaramillo},\ and\ \citenamefont {Panosso~Macedo}}]{Boyanov:2023qqf}%
  \BibitemOpen
  \bibfield  {author} {\bibinfo {author} {\bibfnamefont {V.}~\bibnamefont
  {Boyanov}}, \bibinfo {author} {\bibfnamefont {V.}~\bibnamefont {Cardoso}},
  \bibinfo {author} {\bibfnamefont {K.}~\bibnamefont {Destounis}}, \bibinfo
  {author} {\bibfnamefont {J.~L.}\ \bibnamefont {Jaramillo}},\ and\ \bibinfo
  {author} {\bibfnamefont {R.}~\bibnamefont {Panosso~Macedo}},\ }\bibfield
  {title} {\bibinfo {title} {{Structural aspects of the anti{\textendash}de
  Sitter black hole pseudospectrum}},\ }\href
  {https://doi.org/10.1103/PhysRevD.109.064068} {\bibfield  {journal} {\bibinfo
   {journal} {Phys. Rev. D}\ }\textbf {\bibinfo {volume} {109}},\ \bibinfo
  {pages} {064068} (\bibinfo {year} {2024})},\ \Eprint
  {https://arxiv.org/abs/2312.11998} {arXiv:2312.11998 [gr-qc]} \BibitemShut
  {NoStop}%
\bibitem [{\citenamefont {Cardoso}\ \emph {et~al.}(2018)\citenamefont
  {Cardoso}, \citenamefont {Costa}, \citenamefont {Destounis}, \citenamefont
  {Hintz},\ and\ \citenamefont {Jansen}}]{Cardoso:2017soq}%
  \BibitemOpen
  \bibfield  {author} {\bibinfo {author} {\bibfnamefont {V.}~\bibnamefont
  {Cardoso}}, \bibinfo {author} {\bibfnamefont {J.~L.}\ \bibnamefont {Costa}},
  \bibinfo {author} {\bibfnamefont {K.}~\bibnamefont {Destounis}}, \bibinfo
  {author} {\bibfnamefont {P.}~\bibnamefont {Hintz}},\ and\ \bibinfo {author}
  {\bibfnamefont {A.}~\bibnamefont {Jansen}},\ }\bibfield  {title} {\bibinfo
  {title} {{Quasinormal modes and Strong Cosmic Censorship}},\ }\href
  {https://doi.org/10.1103/PhysRevLett.120.031103} {\bibfield  {journal}
  {\bibinfo  {journal} {Phys. Rev. Lett.}\ }\textbf {\bibinfo {volume} {120}},\
  \bibinfo {pages} {031103} (\bibinfo {year} {2018})},\ \Eprint
  {https://arxiv.org/abs/1711.10502} {arXiv:1711.10502 [gr-qc]} \BibitemShut
  {NoStop}%
\bibitem [{\citenamefont {Courty}\ \emph {et~al.}(2023)\citenamefont {Courty},
  \citenamefont {Destounis},\ and\ \citenamefont {Pani}}]{Courty:2023rxk}%
  \BibitemOpen
  \bibfield  {author} {\bibinfo {author} {\bibfnamefont {A.}~\bibnamefont
  {Courty}}, \bibinfo {author} {\bibfnamefont {K.}~\bibnamefont {Destounis}},\
  and\ \bibinfo {author} {\bibfnamefont {P.}~\bibnamefont {Pani}},\ }\bibfield
  {title} {\bibinfo {title} {{Spectral instability of quasinormal modes and
  strong cosmic censorship}},\ }\href
  {https://doi.org/10.1103/PhysRevD.108.104027} {\bibfield  {journal} {\bibinfo
   {journal} {Phys. Rev. D}\ }\textbf {\bibinfo {volume} {108}},\ \bibinfo
  {pages} {104027} (\bibinfo {year} {2023})},\ \Eprint
  {https://arxiv.org/abs/2307.11155} {arXiv:2307.11155 [gr-qc]} \BibitemShut
  {NoStop}%
\bibitem [{\citenamefont {Destounis}(2026{\natexlab{c}})}]{Destounis:2026xvd}%
  \BibitemOpen
  \bibfield  {author} {\bibinfo {author} {\bibfnamefont {K.}~\bibnamefont
  {Destounis}},\ }\href@noop {} {\bibinfo {title} {{Black-hole ringdown at an
  exceptional point}}} (\bibinfo {year} {2026}{\natexlab{c}}),\ \Eprint
  {https://arxiv.org/abs/2611.10661} {arXiv:2611.10661 [gr-qc]} \BibitemShut
  {NoStop}%
\bibitem [{\citenamefont {Weller}\ \emph {et~al.}(2026)\citenamefont {Weller},
  \citenamefont {Li}, \citenamefont {Wagle}, \citenamefont {Chen},\ and\
  \citenamefont {Yunes}}]{Weller:2026bfn}%
  \BibitemOpen
  \bibfield  {author} {\bibinfo {author} {\bibfnamefont {C.}~\bibnamefont
  {Weller}}, \bibinfo {author} {\bibfnamefont {D.}~\bibnamefont {Li}}, \bibinfo
  {author} {\bibfnamefont {P.}~\bibnamefont {Wagle}}, \bibinfo {author}
  {\bibfnamefont {Y.}~\bibnamefont {Chen}},\ and\ \bibinfo {author}
  {\bibfnamefont {N.}~\bibnamefont {Yunes}},\ }\href@noop {} {\bibinfo {title}
  {{Parity Isospectrality of the Kerr--Newman--de Sitter Black Hole}}}
  (\bibinfo {year} {2026}),\ \Eprint {https://arxiv.org/abs/2610.03701}
  {arXiv:2610.03701 [gr-qc]} \BibitemShut {NoStop}%
\bibitem [{\citenamefont {Cannizzaro}\ \emph {et~al.}(2024)\citenamefont
  {Cannizzaro}, \citenamefont {Spieksma}, \citenamefont {Cardoso},\ and\
  \citenamefont {Ikeda}}]{Cannizzaro:2024yee}%
  \BibitemOpen
  \bibfield  {author} {\bibinfo {author} {\bibfnamefont {E.}~\bibnamefont
  {Cannizzaro}}, \bibinfo {author} {\bibfnamefont {T.~F.~M.}\ \bibnamefont
  {Spieksma}}, \bibinfo {author} {\bibfnamefont {V.}~\bibnamefont {Cardoso}},\
  and\ \bibinfo {author} {\bibfnamefont {T.}~\bibnamefont {Ikeda}},\ }\bibfield
   {title} {\bibinfo {title} {{Impact of a plasma on the relaxation of black
  holes}},\ }\href {https://doi.org/10.1103/PhysRevD.110.L021302} {\bibfield
  {journal} {\bibinfo  {journal} {Phys. Rev. D}\ }\textbf {\bibinfo {volume}
  {110}},\ \bibinfo {pages} {L021302} (\bibinfo {year} {2024})},\ \Eprint
  {https://arxiv.org/abs/2405.05315} {arXiv:2405.05315 [gr-qc]} \BibitemShut
  {NoStop}%
\bibitem [{\citenamefont {Berti}\ \emph {et~al.}(2026)\citenamefont {Berti}
  \emph {et~al.}}]{Berti:2025hly}%
  \BibitemOpen
  \bibfield  {author} {\bibinfo {author} {\bibfnamefont {E.}~\bibnamefont
  {Berti}} \emph {et~al.},\ }\bibfield  {title} {\bibinfo {title} {{Black hole
  spectroscopy: from theory to experiment}},\ }\href
  {https://doi.org/10.1088/1361-6382/ae59e2} {\bibfield  {journal} {\bibinfo
  {journal} {Class. Quant. Grav.}\ }\textbf {\bibinfo {volume} {43}},\ \bibinfo
  {pages} {123001} (\bibinfo {year} {2026})},\ \Eprint
  {https://arxiv.org/abs/2505.23895} {arXiv:2505.23895 [gr-qc]} \BibitemShut
  {NoStop}%
\bibitem [{\citenamefont {Cardoso}\ \emph
  {et~al.}(2022{\natexlab{a}})\citenamefont {Cardoso}, \citenamefont
  {Destounis}, \citenamefont {Duque}, \citenamefont {Macedo},\ and\
  \citenamefont {Maselli}}]{Cardoso:2021wlq}%
  \BibitemOpen
  \bibfield  {author} {\bibinfo {author} {\bibfnamefont {V.}~\bibnamefont
  {Cardoso}}, \bibinfo {author} {\bibfnamefont {K.}~\bibnamefont {Destounis}},
  \bibinfo {author} {\bibfnamefont {F.}~\bibnamefont {Duque}}, \bibinfo
  {author} {\bibfnamefont {R.~P.}\ \bibnamefont {Macedo}},\ and\ \bibinfo
  {author} {\bibfnamefont {A.}~\bibnamefont {Maselli}},\ }\bibfield  {title}
  {\bibinfo {title} {{Black holes in galaxies: Environmental impact on
  gravitational-wave generation and propagation}},\ }\href
  {https://doi.org/10.1103/PhysRevD.105.L061501} {\bibfield  {journal}
  {\bibinfo  {journal} {Phys. Rev. D}\ }\textbf {\bibinfo {volume} {105}},\
  \bibinfo {pages} {L061501} (\bibinfo {year} {2022}{\natexlab{a}})},\ \Eprint
  {https://arxiv.org/abs/2109.00005} {arXiv:2109.00005 [gr-qc]} \BibitemShut
  {NoStop}%
\bibitem [{\citenamefont {Pezzella}\ \emph {et~al.}(2025)\citenamefont
  {Pezzella}, \citenamefont {Destounis}, \citenamefont {Maselli},\ and\
  \citenamefont {Cardoso}}]{Pezzella:2024tkf}%
  \BibitemOpen
  \bibfield  {author} {\bibinfo {author} {\bibfnamefont {L.}~\bibnamefont
  {Pezzella}}, \bibinfo {author} {\bibfnamefont {K.}~\bibnamefont {Destounis}},
  \bibinfo {author} {\bibfnamefont {A.}~\bibnamefont {Maselli}},\ and\ \bibinfo
  {author} {\bibfnamefont {V.}~\bibnamefont {Cardoso}},\ }\bibfield  {title}
  {\bibinfo {title} {{Quasinormal modes of black holes embedded in halos of
  matter}},\ }\href {https://doi.org/10.1103/PhysRevD.111.064026} {\bibfield
  {journal} {\bibinfo  {journal} {Phys. Rev. D}\ }\textbf {\bibinfo {volume}
  {111}},\ \bibinfo {pages} {064026} (\bibinfo {year} {2025})},\ \Eprint
  {https://arxiv.org/abs/2412.18651} {arXiv:2412.18651 [gr-qc]} \BibitemShut
  {NoStop}%
\bibitem [{\citenamefont {Destounis}\ and\ \citenamefont
  {Pezzella}(2026)}]{Destounis:2026mft}%
  \BibitemOpen
  \bibfield  {author} {\bibinfo {author} {\bibfnamefont {K.}~\bibnamefont
  {Destounis}}\ and\ \bibinfo {author} {\bibfnamefont {L.}~\bibnamefont
  {Pezzella}},\ }\href@noop {} {\bibinfo {title} {{Quasinormal modes of black
  holes in astrophysical environments: Rainbow in the dark matter}}} (\bibinfo
  {year} {2026}),\ \Eprint {https://arxiv.org/abs/2611.33295} {arXiv:2611.33295
  [gr-qc]} \BibitemShut {NoStop}%
\bibitem [{\citenamefont {Cardoso}\ \emph
  {et~al.}(2022{\natexlab{b}})\citenamefont {Cardoso}, \citenamefont
  {Destounis}, \citenamefont {Duque}, \citenamefont {Panosso~Macedo},\ and\
  \citenamefont {Maselli}}]{Cardoso:2022whc}%
  \BibitemOpen
  \bibfield  {author} {\bibinfo {author} {\bibfnamefont {V.}~\bibnamefont
  {Cardoso}}, \bibinfo {author} {\bibfnamefont {K.}~\bibnamefont {Destounis}},
  \bibinfo {author} {\bibfnamefont {F.}~\bibnamefont {Duque}}, \bibinfo
  {author} {\bibfnamefont {R.}~\bibnamefont {Panosso~Macedo}},\ and\ \bibinfo
  {author} {\bibfnamefont {A.}~\bibnamefont {Maselli}},\ }\bibfield  {title}
  {\bibinfo {title} {{Gravitational Waves from Extreme-Mass-Ratio Systems in
  Astrophysical Environments}},\ }\href
  {https://doi.org/10.1103/PhysRevLett.129.241103} {\bibfield  {journal}
  {\bibinfo  {journal} {Phys. Rev. Lett.}\ }\textbf {\bibinfo {volume} {129}},\
  \bibinfo {pages} {241103} (\bibinfo {year} {2022}{\natexlab{b}})},\ \Eprint
  {https://arxiv.org/abs/2210.01133} {arXiv:2210.01133 [gr-qc]} \BibitemShut
  {NoStop}%
\bibitem [{\citenamefont {Mollicone}\ and\ \citenamefont
  {Destounis}(2025)}]{Mollicone:2024lxy}%
  \BibitemOpen
  \bibfield  {author} {\bibinfo {author} {\bibfnamefont {A.}~\bibnamefont
  {Mollicone}}\ and\ \bibinfo {author} {\bibfnamefont {K.}~\bibnamefont
  {Destounis}},\ }\bibfield  {title} {\bibinfo {title} {{Superradiance of
  charged black holes embedded in dark matter halos}},\ }\href
  {https://doi.org/10.1103/PhysRevD.111.024017} {\bibfield  {journal} {\bibinfo
   {journal} {Phys. Rev. D}\ }\textbf {\bibinfo {volume} {111}},\ \bibinfo
  {pages} {024017} (\bibinfo {year} {2025})},\ \Eprint
  {https://arxiv.org/abs/2410.11952} {arXiv:2410.11952 [gr-qc]} \BibitemShut
  {NoStop}%
\bibitem [{\citenamefont {Gibbons}(1975)}]{Gibbons:1975kk}%
  \BibitemOpen
  \bibfield  {author} {\bibinfo {author} {\bibfnamefont {G.~W.}\ \bibnamefont
  {Gibbons}},\ }\bibfield  {title} {\bibinfo {title} {{Vacuum Polarization and
  the Spontaneous Loss of Charge by Black Holes}},\ }\href
  {https://doi.org/10.1007/BF01609829} {\bibfield  {journal} {\bibinfo
  {journal} {Commun. Math. Phys.}\ }\textbf {\bibinfo {volume} {44}},\ \bibinfo
  {pages} {245} (\bibinfo {year} {1975})}\BibitemShut {NoStop}%
\bibitem [{\citenamefont {Gong}\ \emph {et~al.}(2019)\citenamefont {Gong},
  \citenamefont {Cao}, \citenamefont {Gao},\ and\ \citenamefont
  {Zhang}}]{Gong:2019aqa}%
  \BibitemOpen
  \bibfield  {author} {\bibinfo {author} {\bibfnamefont {Y.}~\bibnamefont
  {Gong}}, \bibinfo {author} {\bibfnamefont {Z.}~\bibnamefont {Cao}}, \bibinfo
  {author} {\bibfnamefont {H.}~\bibnamefont {Gao}},\ and\ \bibinfo {author}
  {\bibfnamefont {B.}~\bibnamefont {Zhang}},\ }\bibfield  {title} {\bibinfo
  {title} {{On neutralization of charged black holes}},\ }\href
  {https://doi.org/10.1093/mnras/stz1904} {\bibfield  {journal} {\bibinfo
  {journal} {Mon. Not. Roy. Astron. Soc.}\ }\textbf {\bibinfo {volume} {488}},\
  \bibinfo {pages} {2722} (\bibinfo {year} {2019})},\ \Eprint
  {https://arxiv.org/abs/1907.05239} {arXiv:1907.05239 [gr-qc]} \BibitemShut
  {NoStop}%
\bibitem [{\citenamefont {Zaja{\v{c}}ek}\ \emph {et~al.}(2018)\citenamefont
  {Zaja{\v{c}}ek}, \citenamefont {Tursunov}, \citenamefont {Eckart},\ and\
  \citenamefont {Britzen}}]{Zajacek:2018ycb}%
  \BibitemOpen
  \bibfield  {author} {\bibinfo {author} {\bibfnamefont {M.}~\bibnamefont
  {Zaja{\v{c}}ek}}, \bibinfo {author} {\bibfnamefont {A.}~\bibnamefont
  {Tursunov}}, \bibinfo {author} {\bibfnamefont {A.}~\bibnamefont {Eckart}},\
  and\ \bibinfo {author} {\bibfnamefont {S.}~\bibnamefont {Britzen}},\
  }\bibfield  {title} {\bibinfo {title} {{On the charge of the Galactic centre
  black hole}},\ }\href {https://doi.org/10.1093/mnras/sty2182} {\bibfield
  {journal} {\bibinfo  {journal} {Mon. Not. Roy. Astron. Soc.}\ }\textbf
  {\bibinfo {volume} {480}},\ \bibinfo {pages} {4408} (\bibinfo {year}
  {2018})},\ \Eprint {https://arxiv.org/abs/1808.07327} {arXiv:1808.07327
  [astro-ph.GA]} \BibitemShut {NoStop}%
\bibitem [{\citenamefont {Dolan}(2008)}]{Dolan:2008kf}%
  \BibitemOpen
  \bibfield  {author} {\bibinfo {author} {\bibfnamefont {S.~R.}\ \bibnamefont
  {Dolan}},\ }\bibfield  {title} {\bibinfo {title} {{Scattering and Absorption
  of Gravitational Plane Waves by Rotating Black Holes}},\ }\href
  {https://doi.org/10.1088/0264-9381/25/23/235002} {\bibfield  {journal}
  {\bibinfo  {journal} {Class. Quant. Grav.}\ }\textbf {\bibinfo {volume}
  {25}},\ \bibinfo {pages} {235002} (\bibinfo {year} {2008})},\ \Eprint
  {https://arxiv.org/abs/0801.3805} {arXiv:0801.3805 [gr-qc]} \BibitemShut
  {NoStop}%
\bibitem [{\citenamefont {Yoshida}(2026)}]{Yoshida:2026yly}%
  \BibitemOpen
  \bibfield  {author} {\bibinfo {author} {\bibfnamefont {D.}~\bibnamefont
  {Yoshida}},\ }\href@noop {} {\bibinfo {title} {{Separation of variables for
  coupled radiative perturbations of Kerr-Newman-de Sitter black holes}}}
  (\bibinfo {year} {2026}),\ \Eprint {https://arxiv.org/abs/2610.20500}
  {arXiv:2610.20500 [gr-qc]} \BibitemShut {NoStop}%
\bibitem [{\citenamefont {Adamo}\ \emph {et~al.}(2009)\citenamefont {Adamo},
  \citenamefont {Kozameh},\ and\ \citenamefont {Newman}}]{Adamo:2009vu}%
  \BibitemOpen
  \bibfield  {author} {\bibinfo {author} {\bibfnamefont {T.~M.}\ \bibnamefont
  {Adamo}}, \bibinfo {author} {\bibfnamefont {C.~N.}\ \bibnamefont {Kozameh}},\
  and\ \bibinfo {author} {\bibfnamefont {E.~T.}\ \bibnamefont {Newman}},\
  }\bibfield  {title} {\bibinfo {title} {{Null Geodesic Congruences,
  Asymptotically Flat Space-Times and Their Physical Interpretation}},\ }\href
  {https://doi.org/10.12942/lrr-2009-6} {\bibfield  {journal} {\bibinfo
  {journal} {Living Rev. Rel.}\ }\textbf {\bibinfo {volume} {12}},\ \bibinfo
  {pages} {6} (\bibinfo {year} {2009})},\ \Eprint
  {https://arxiv.org/abs/0906.2155} {arXiv:0906.2155 [gr-qc]} \BibitemShut
  {NoStop}%
\bibitem [{\citenamefont {Kozameh}\ and\ \citenamefont
  {Newman}(2005)}]{Kozameh:2005ur}%
  \BibitemOpen
  \bibfield  {author} {\bibinfo {author} {\bibfnamefont {C.~N.}\ \bibnamefont
  {Kozameh}}\ and\ \bibinfo {author} {\bibfnamefont {E.~T.}\ \bibnamefont
  {Newman}},\ }\bibfield  {title} {\bibinfo {title} {{The Large footprints of
  H-space on asymptotically flat space-times}},\ }\href
  {https://doi.org/10.1088/0264-9381/22/22/001} {\bibfield  {journal} {\bibinfo
   {journal} {Class. Quant. Grav.}\ }\textbf {\bibinfo {volume} {22}},\
  \bibinfo {pages} {4659} (\bibinfo {year} {2005})},\ \Eprint
  {https://arxiv.org/abs/gr-qc/0504022} {arXiv:gr-qc/0504022} \BibitemShut
  {NoStop}%
\end{thebibliography}%
\end{document}